\documentclass[sigconf,nonacm]{acmart}
\AtBeginDocument{%
  }

\usepackage{listings}
\usepackage{xcolor}

\newcommand{\revised}[1]{{\color{black} #1}}
\definecolor{promptgray}{RGB}{248,249,251}
\definecolor{promptframe}{RGB}{205,211,220}

\lstdefinestyle{driftprompt}{
  basicstyle=\ttfamily\footnotesize,
  backgroundcolor=\color{promptgray},
  frame=single,
  rulecolor=\color{promptframe},
  framesep=5pt,
  breaklines=true,
  columns=fullflexible,
  keepspaces=true,
  showstringspaces=false,
  captionpos=b
}
\usepackage{array}
\begin{document}

\title{DRIFT: Supporting Progressive Integration of Social Media Discoveries into Evolving Travel Plans}

\author{Xinfang Tian}
\affiliation{
  \institution{School of Data Science, Fudan University}
  \city{Shanghai}
  \country{China}}
\email{xinfangtian0206@163.com}

\author{Zheng Ju}
\affiliation{
  \institution{School of Data Science, Fudan University}
  \city{Shanghai}
  \country{China}}
\email{eternally020731@gmail.com}

\author{Yi Shan}
\affiliation{
  \institution{School of Data Science, Fudan University}
  \city{Shanghai}
  \country{China}}
\email{24110980006@m.fudan.edu.cn}

\author{Jun-Hsiang Yao}
\affiliation{
  \institution{School of Data Science, Fudan University}
  \city{Shanghai}
  \country{China}}
\email{rxyao24@m.fudan.edu.cn}

\author{Yuheng Zhao}
\authornote{Corresponding authors.}
\affiliation{%
  \institution{ELLIS Institute Finland, Aalto University}
  \city{Espoo}
  \country{Finland}
}
\email{yuheng.zhao@aalto.fi}

\author{Siming Chen}
\authornotemark[1]
\affiliation{%
  \institution{School of Data Science, Fudan University}
  \city{Shanghai}
  \country{China}
}
\email{simingchen@fudan.edu.cn}

\renewcommand{\shortauthors}{Tian et al.}

\begin{abstract}
Travel itineraries continue to evolve as travelers discover new places and activities through social media and other online sources.
Existing tools support place extraction and itinerary generation, but offer limited support for assessing and integrating new discoveries into evolving plans.
A formative study identified three challenges: preserving source context and reasons for interest, assessing consequences for the current itinerary, and coordinating changes across interdependent itinerary elements. 
We present DRIFT, a prototype system that supports progressive integration by transforming selected content into editable, source-linked planning candidates, projecting their prospective effects on the current itinerary, and separating proposed revisions from accepted changes. 
\revised{A within-subjects study (N=12) found higher itinerary satisfaction and lower perceived workload with DRIFT.} These findings highlight the value of progressive discovery integration and consequence-aware itinerary revision during continued browsing.

\end{abstract}


\begin{teaserfigure}
 \includegraphics[width=\textwidth]{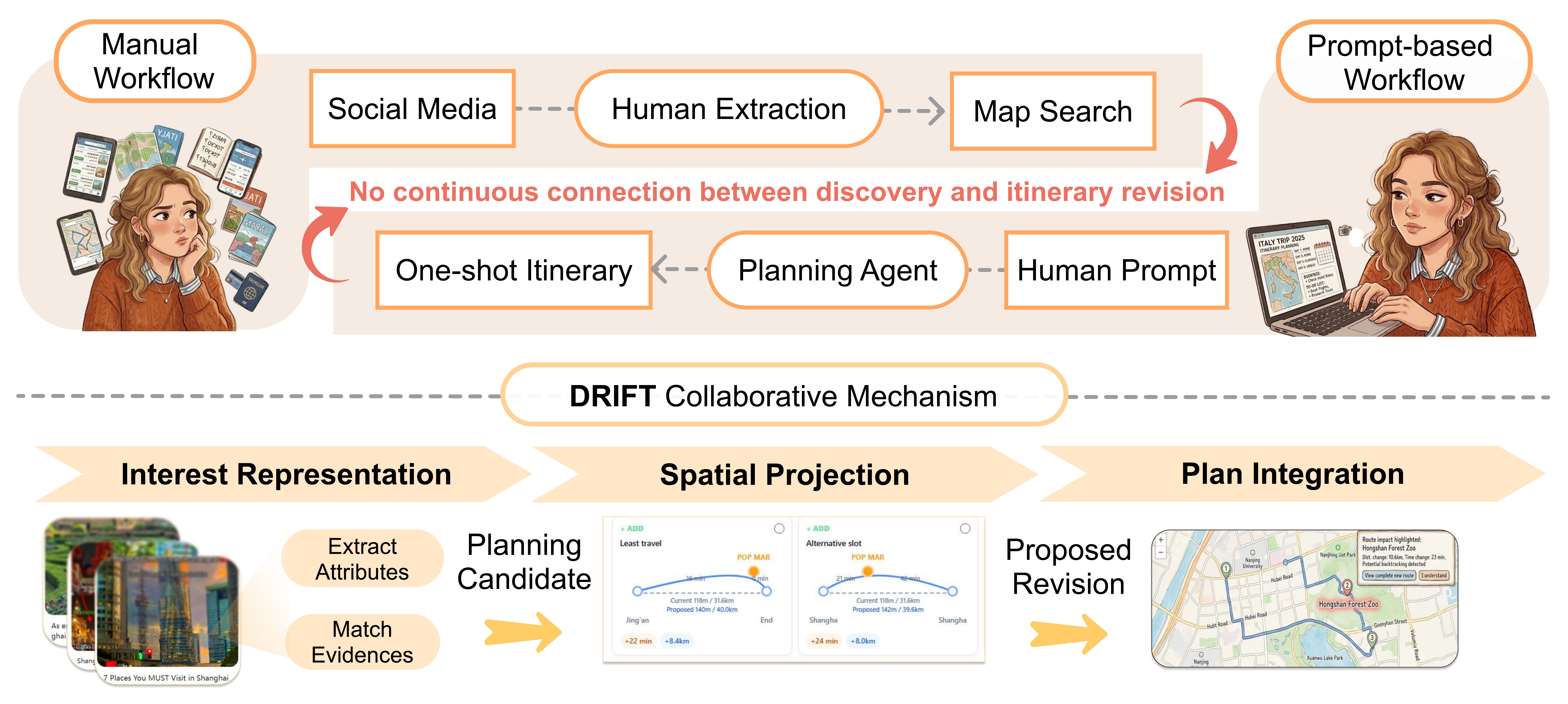}
  \caption{Overview of the gap between online discovery and itinerary revision and DRIFT's collaborative mechanism for bridging it. Manual workflows require travelers to transfer discoveries across tools, while prompt-based workflows typically regenerate a one-shot itinerary. DRIFT connects continued
discovery to itinerary revision through three stages: Interest
Representation creates a source-linked Planning Candidate, Spatial
Projection presents its possible consequences as a proposed revision,
and Plan Integration updates the itinerary.}
  \Description{The diagram has two rows. The top row shows a manual workflow from social media through human extraction to map search, followed by a prompt-based workflow from a human prompt through a planning agent to a one-shot itinerary. Red curved arrows and a central label highlight the lack of a continuous connection between discovery and itinerary revision. Below a dashed divider, three connected stages run from left to right: Interest Representation extracts attributes and matches evidence from captured social media content to create a planning candidate; Spatial Projection previews alternative revisions and their consequences; and Plan Integration incorporates a selected revision into the itinerary, illustrated by an updated route on a map.}
  \label{fig:teaser}
\end{teaserfigure}

\maketitle

\section{Introduction}
\label{sec:introduction}

Travel itineraries evolve through continued search, comparison, and revision. As new opportunities and constraints emerge, travelers adjust their arrangements \cite{decrop2004planning,hyde2003nature}; their search goals and information sources also change over time \cite{pan2006online,zarezadeh2023online}. Social media contributes to this process by exposing travelers to new places and experiences. Images, narratives, comments, and personal accounts can shape destination perceptions and choices \cite{wang2022impact} and motivate new travel interests \cite{dai2022travel}. Yet discovering an appealing place does not determine whether or how it should enter the current itinerary. Travelers must interpret why it matters, assess how it fits the trip, and understand which existing arrangements it may affect. Continued browsing therefore creates a problem of plan evolution, not only place discovery.

Social traces have been used to identify places and construct itineraries \cite{dechoudhury2010automatic}. Optimization and constraint-solving methods organize places, times, and preferences into feasible routes \cite{tang2024itinera,ju2024globe}, while LLM benchmarks examine whether agents can gather information and satisfy travel constraints \cite{xie2024travelplanner}. PlaceWeave transforms social-video narratives into provenance-linked place knowledge for place understanding and itinerary composition \cite{gao2026placeweave}. \revised{We focus on continued browsing after an itinerary has begun to take shape, when new discoveries can prompt interest without immediately determining a revision. Travelers need to retain these discoveries and their source context for reconsideration as planning continues. They also need to inspect which existing activities an addition or replacement would affect, and how routes and timing would change, before revising the itinerary.}

To understand how travelers incorporate new discoveries into their plans during browsing, we conducted a formative study with six participants. Participants first explored initial arrangements with an LLM and then continued planning with social media, maps, and note-taking tools. We identified three challenges: preserving the context behind discoveries, assessing their effects on existing arrangements, and incorporating them while retaining control over the rest of the itinerary.

These observations led us to distinguish \revised{user-generated content (UGC)} discoveries from itinerary items. A discovery retains the source and experience that prompted interest, but its planning role remains open; an itinerary item records a concrete arrangement. Inspired by incremental formalization~\cite{shipmaniii1999formality}, we frame the incorporation of discoveries into an evolving itinerary as progressive integration: discoveries gain planning structure as editable candidates, while users can reassess them against the current itinerary before committing changes.

We present DRIFT, an interactive prototype system that supports the progressive integration of discoveries during continued social-media browsing. \revised{DRIFT addresses two connected aspects of this process. \textbf{Continuous Discovery Integration} allows travelers to retain discoveries as editable, source-linked planning candidates, defer decisions, and reconsider candidates as the itinerary evolves. \textbf{Consequence-aware Plan Revision} makes a proposed change relative to the current itinerary an explicit object of assessment, allowing travelers to inspect its effects on existing activities, routes, and timing before adopting it.} Three mechanisms support this process: \textit{Interest Representation} constructs candidates and links their fields to source evidence; \revised{\textit{Spatial Projection} previews the consequences of adding or replacing a place; and \textit{Plan Integration} supports applying, deferring, and further adjusting revisions. Each updated itinerary becomes the reference for subsequent assessments.}

We evaluated DRIFT in a within-subjects laboratory study with 12 participants. Participants reported higher itinerary satisfaction and lower perceived workload with DRIFT. \revised{Behavioral and interview findings showed how participants used plan-relative previews to weigh addition and replacement alternatives, and returned to deferred candidates after revising other arrangements. These findings suggest that a discovery's fit can change as the itinerary evolves. Supporting progressive integration therefore involves preserving undecided candidates and their context while allowing travelers to assess possible revisions against updated arrangements.}
This work makes three contributions:
\begin{itemize}
    \item A formative study (\(N=6\)) that summarizes travelers’ challenges in preserving discovery context, assessing plan-relative consequences, and coordinating incremental itinerary revisions during continued browsing.
    \item \revised{DRIFT, an interactive system that supports Continuous Discovery Integration and Consequence-aware Plan Revision through source-linked planning candidates and previews of proposed changes relative to the current itinerary.}
    \item \revised{A user study (\(N=12\)) showing how travelers use plan-relative previews to weigh itinerary changes and revisit earlier decisions as new discoveries emerge, alongside evidence of higher itinerary satisfaction and lower perceived workload.}
\end{itemize}
\section{Related Work}
\label{sec:related-work}

We review three lines of research that inform DRIFT: social-media information foraging for travel, spatiotemporal itinerary planning, and mixed-initiative planning and revision.

\subsection{Social-Media Information Foraging for Travel}

Travel planning develops through iterative information seeking rather than a single specification of destinations and constraints. Travelers combine different sources across planning stages, revisit earlier choices, and refine their interests as new possibilities emerge~\cite{bieger2004information,xiang2010role,zarezadeh2023online,decrop2004planning,fardous2021group}. Social media contributes to this process by presenting places through images, narratives, comments, and accounts of prior visits. Research on travel UGC has examined how source credibility, content characteristics, and platform-specific presentation shape information adoption and travel decisions~\cite{ayeh2013predicting,ayeh2015travellers,ukpabi2018what,wang2022impact}. Experiential narratives and short-form videos may further elicit travel inspiration before users can articulate a place or activity as an explicit planning requirement~\cite{dai2022travel,fang2023how,diep2025tiktok}. Place-oriented systems and geographic analyses similarly show that social traces can communicate personal perspectives and situated knowledge beyond conventional \revised{point-of-interest (POI)} attributes~\cite{cranshaw2014curated,johnson2016geography}. Together, this work establishes UGC not only as a source for satisfying existing information needs, but also as material through which travel interests take shape.

Research on sensemaking provides methods for carrying information discovered during browsing into subsequent work. Constructing and populating an appropriate representation is itself a substantial part of information work~\cite{pirolli2005sensemaking,kittur2013costs}. In-situ tools reduce this cost by helping users capture, triage, compare, and organize materials without leaving the browsing context~\cite{kuznetsov2022fuse,liu2022wigglite,liu2022crystalline,liu2024selenite}. Provenance-aware interfaces complement these representations by connecting interpreted information to supporting sources, enabling users to inspect claims, credibility cues, and possible omissions~\cite{hughes2024viblio,feng2023examining,martinboyle2026papertrail}. These systems demonstrate how online materials can remain structured and inspectable as they move beyond their original pages.

\revised{Building on capture and provenance-aware representations, DRIFT supports \textit{Continuous Discovery Integration} during ongoing travel planning. Discoveries remain editable, source-linked candidates that travelers can retain without immediately changing the itinerary, then reconsider as their plans evolve while revisiting the original source context.}

\subsection{Spatiotemporal Itinerary Planning}

Itinerary-planning research provides computational foundations for selecting and sequencing places under spatial, temporal, budgetary, and mobility constraints~\cite{gavalas2014survey,vansteenwegen2010trip,ruizmeza2022systematic}. Related approaches have used geotagged social traces to construct routes and coordinated local activity suggestions with global planning constraints~\cite{dechoudhury2010automatic,zhang2012human}. This body of work shows how a set of candidate places can be transformed into an executable itinerary through routing, ordering, and constraint reasoning.

LLM-based travel planners extend these methods by translating natural-language requirements into candidate places, constraints, and itinerary structures. Existing systems combine language interaction with spatial optimization, symbolic constraint solving, and personalized recommendation~\cite{tang2024itinera,ju2024globe,chen2024travelagent}. Recent benchmarks broaden this problem to include realistic information retrieval, tool use, fine-grained spatiotemporal constraints, implicit and personalized requirements, and multi-turn revision~\cite{xie2024travelplanner,chaudhuri2025tripcraft,wang2025triptailor,ni2025tprag,deng2025retail,cheng2025beyond}. Together, these studies provide increasingly capable methods for generating and repairing feasible travel plans from expressed or inferred requirements.

Content-grounded travel systems further connect online materials with place understanding and itinerary formation. PlaceWeave constructs an evidence-linked place knowledge graph from social-video narratives and combines source inspection, spatial exploration, and an editable route planner with route, timeline, and opening-hours information~\cite{gao2026placeweave}. Roamify generates personalized itineraries from travel materials collected during browsing~\cite{udandarao2025roamify}, while AlterAtlas supports the inspection and revision of generated plans through editable personas and simulation~\cite{huang2026alteratlas}. These systems demonstrate complementary ways of carrying online content into itinerary generation and validation.

\revised{Building on content-grounded itinerary planning, DRIFT focuses on \textit{Consequence-aware Plan Revision} when continued browsing introduces new discoveries. Its object of assessment is a proposed change relative to the current itinerary: travelers can compare how adding or replacing a place would affect existing activities, routes, and travel time before adopting it. This makes the adjustments needed to accommodate a discovery available for inspection.}

\subsection{Mixed-Initiative Planning and Revision}

Mixed-initiative research provides a basis for deciding how users and computational systems should contribute to a shared planning process. Foundational work frames mixed initiative in terms of coordinating complementary capabilities, choosing appropriate moments for system intervention, communicating system state, and preserving opportunities for correction~\cite{allen1999mixed,horvitz1999principles,amershi2019guidelines}. Research on mixed-initiative generative systems further considers how initiative can shift across an evolving workflow rather than being assigned once to either the user or the system~\cite{lin2023beyond}. This perspective is relevant to travel planning because some activities, such as information transformation and route calculation, are amenable to computational assistance, whereas experiential evaluation and trade-offs remain situated in the traveler's judgment.

Inspectable intermediate representations operationalize this division of labor. Existing systems expose AI-supported processes as editable chains, manipulable outputs, executable plans, or structured decision materials~\cite{wu2022aichains,masson2024directgpt,feng2026cocoa,liu2019unakite,fok2024marco,kang2023synergi}. These representations allow users to inspect model interpretations and revise intermediate state before it propagates through the remainder of a workflow. They also shift human--AI interaction from accepting a final response toward coordinating contributions around shared objects.

Work on persistent and evolving AI state adds a further distinction between proposing and applying a change. Semantic Commit, for example, exposes the effects and conflicts of an updated intent specification before users incorporate it into AI memory~\cite{vaithilingam2025semantic}. This work suggests that user control depends not only on whether an output can be edited, but also on whether the system distinguishes tentative interpretations from accepted state. At the same time, repeatedly articulating goals, evaluating outputs, and supervising model behavior can impose additional metacognitive and interaction costs~\cite{tankelevitch2024metacognitive,bucinca2021trust}. Travel-related research similarly indicates that delegating the reduction of alternatives to AI can change how users experience the resulting decision~\cite{shin2025chatgpt}. These findings motivate a division of labor that offloads coordination without removing the judgments through which users develop confidence and ownership.

DRIFT applies these principles by distinguishing retained candidates, projected revisions, and accepted itinerary changes. \revised{This allows a discovery's planning role to develop through inspection, assessment, and deferral. Each accepted revision updates the context for subsequent assessments, connecting continued discovery with reconsideration of unresolved candidates.}

\section{Formative Study}
\label{sec:formative-study}

We conducted a formative study with six participants to understand how travelers bring social-media discoveries into plans that continue to evolve during browsing. We examined how travelers preserved the context of new discoveries, assessed their planning implications, and revised their plans incrementally to incorporate them. These observations informed the design of DRIFT.

\subsection{Method}

\paragraph{Participants.}
We recruited six participants through social media and university forums. All had previously led the planning of real-world trips, regularly used Rednote to seek travel information, and were familiar with LLM-based conversational tools. Their planning priorities included photography, public transportation, cultural heritage, time efficiency, flexibility, and cost.

\paragraph{Study procedure.}
Each session consisted of a 40-minute observational planning task followed by a 15-minute semi-structured interview. With participants' consent, we recorded their screens and audio.

Participants planned a two-day trip to a city they were interested in but knew relatively little about. They first used a Travel Agent to obtain an initial set of suggestions. This output provided a partially structured starting point rather than a plan they had to accept or correct; participants could retain, modify, or disregard any part of it.

Participants then continued planning with their usual tools, including Rednote, maps, search engines, booking services, note-taking tools, and the Qwen Travel Agent. They thought aloud about what they were looking for, why particular content interested them, what information they were checking, and how new discoveries affected their emerging itineraries. After the task, participants walked us through their resulting plans and reflected on specific episodes of discovery, comparison, and revision.

\paragraph{Data collection and analysis.}
Our data included screen and audio recordings, interview transcripts, observational notes, initial Travel Agent suggestions, resulting itineraries, and intermediate materials such as screenshots and notes. We conducted a thematic analysis. The first author conducted open coding of the data, focusing on information sources, capture practices, source assessment, spatiotemporal reasoning, and itinerary modification. We then grouped related codes around recurring transitions through which selected content became actionable in an evolving itinerary. Exploratory post-task ratings were used only to contextualize participants' accounts, not to support population-level comparisons. All quotations were translated from Chinese by the authors.

\subsection{Findings}

Participants did not simply accept or reject the Travel Agent's output. Some used it as an initial structure, whereas others retained individual suggestions or reorganized most of the plan. They also assigned different roles to different sources: UGC supported experiential discovery and access to recent accounts, maps supported spatial reasoning, and official or booking sources provided actionable details. Our analysis identified three recurring challenges as participants moved from browsing to planning: preserving discovery context, assessing planning implications, and revising plans incrementally as further discoveries emerged.

\subsubsection{C1: Loss of Context When Discoveries Became Planning Candidates}

Participants considered more than place names or categories when deciding what to pursue. Images, descriptions, comments, and accounts of prior visits helped them understand what an experience might offer and why it mattered to their trip. P1 used visual posts to find locations that matched her emerging interest in photographing plum blossoms; she found the initial suggestions ``rather official and brief'' because ``they did not specifically tell me where I could find plum blossoms.'' P2 similarly explained, ``If I cannot see what it looks like, I am not interested.'' Participants also assessed the evidence supporting recommendations: P3 consulted heritage registers and knowledgeable acquaintances, P4 checked authors' profiles and comments for promotional content, and P5 wanted to retain links to the posts she had consulted. Yet when participants moved a discovery into maps or notes, they transferred the place name while leaving much of this context behind. Revisiting the candidate later required reopening the original material and reconstructing why it had been selected. Participants did not consistently struggle to formulate search terms; the recurring breakdown came after discovery, when context-rich content had to become a planning candidate. We therefore characterize \textbf{C1} as a loss of discovery context during planning: the source, experiential attributes, and selection rationale became detached from the resulting planning candidate.

\subsubsection{C2: Difficulty Assessing the Planning Implications of New Discoveries}

Finding an appealing place did not establish whether it was practical to include. Participants had to relate each candidate to travel time, visit duration, activity order, transportation, and other constraints in the developing plan. P2 moved between UGC and a map to group and order candidates, only to find that the resulting sequence required substantial backtracking: ``I would have had to go back the way I came.'' P1 reconsidered activities around public transportation, hotel checkout, and luggage storage, while P4 rejected a two-day schedule after learning that one attraction required more time than allocated. P5 considered weather-dependent alternatives, and P6 adapted places from a three-day guide to a two-day trip. The subjective burden varied: P1 found information transfer highly effortful, whereas P3 regarded tool switching as familiar planning work. Even so, P3 described the comparison itself as demanding: ``Eliminating options takes a lot of thought. The tedious part is that you have to consider time.'' \revised{These contrasting accounts suggest that tool switching was only one aspect of the difficulty; the central challenge was assembling the relationships needed to assess a candidate's implications for the developing itinerary.} We therefore characterize \textbf{C2} as difficulty assessing planning implications: participants had no single view of how a discovery related to the time, route, order, and constraints of their developing plans.

\subsubsection{C3: Incorporating New Discoveries Required Reworking the Plan}

Once participants decided to incorporate a discovery, they often had to revise surrounding arrangements. P1 changed both destinations and travel mode, then reorganized the final day because the initial plan ``did not consider the hotel checkout time, or whether I would want to carry my luggage around.'' P2 similarly reordered several places to avoid backtracking. The scope of these revisions varied as planning continued. P3 retained a spatial cluster when a new place required only a small detour, whereas P4 replaced a full-day schedule after learning that one attraction needed more time. P5 kept alternatives for weather-sensitive activities without fixing the itinerary minute by minute, and P6 wanted places to remain individually replaceable and reorderable. These cases show that assessing a discovery and incorporating it were distinct tasks: participants still had to decide what to retain, what to revise, and what to leave open. They developed their plans through additions, replacements, reorderings, and deferred decisions rather than through a single regeneration step. We therefore characterize \textbf{C3} as an incremental-revision challenge: participants had to update related arrangements while retaining decisions that remained useful.

\subsection{Design Goals}

Based on these challenges, we derived three design goals for supporting travel planning as discoveries continue to emerge. Under these goals, AI structures information and presents possible implications, while travelers interpret the output and decide how their plans change.

\paragraph{DG1. Preserve and Structure Discovery Context for Planning.}
C1 indicates that a place name alone cannot capture the experience, evidence, and personal rationale behind a discovery. The system should retain links to the original UGC while representing relevant places, activities, and experiential attributes as an editable planning candidate. Travelers should be able to inspect and correct this interpretation as their interests develop.

\paragraph{DG2. Make the Planning Implications of New Discoveries Inspectable.}
C2 indicates that whether and how a discovery fits depends on its relationship to the developing plan. The system should show the candidate's implications for travel time, visit duration, activity order, transportation options, and other constraints. It should make the assumptions behind these projections visible and support comparison without presenting one arrangement as optimal.

\paragraph{DG3. Support Incremental Plan Revision During Continued Discovery.}
C3 indicates that plans evolve through revisions of different types and scopes as new discoveries emerge. The system should let travelers add, replace, reorder, or defer candidates while preserving arrangements they do not intend to change. System-generated revisions should remain editable proposals until travelers decide whether and how to apply them, allowing the itinerary to develop through successive updates rather than repeated full regeneration.

DRIFT operationalizes these goals through \emph{Interest Representation}, \emph{Spatial Projection}, and \emph{Plan Integration}. These mechanisms respectively preserve and structure discovery context, make planning implications inspectable, and support incremental revision as browsing continues.

\begin{figure*}[t]
    \centering
    \includegraphics[width=\textwidth]
    {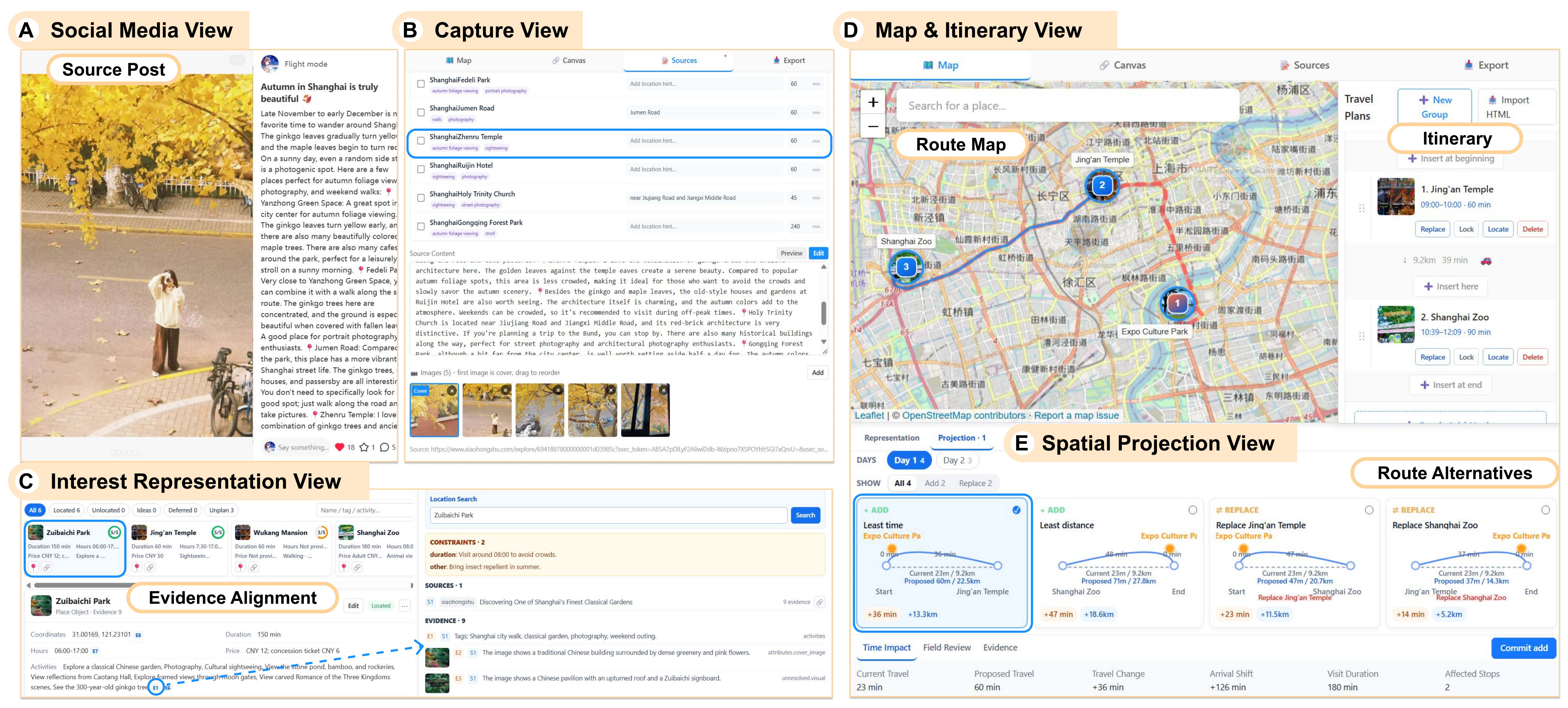}
    \caption{The DRIFT interface. (A) Travelers browse and select source content in the Social Media View. (B) The Capture View presents extracted places and activities as editable candidate drafts. (C) The Interest Representation View presents candidate attributes and their links to source evidence for inspection and revision. (D) The Map \& Itinerary View displays candidate locations, the current route, and itinerary activities. (E) The Spatial Projection View presents provisional Add and Replace alternatives, their effects on the itinerary, and field and evidence comparisons before confirmation. Map data © OpenStreetMap contributors (\url{https://www.openstreetmap.org/copyright}).}
    \Description{Five labeled interface views are arranged in two columns. The upper left contains A, a social-media post with a photograph and text, and B, a capture panel with selectable candidate drafts and captured source content. Below them, C displays candidate cards, the selected candidate details, and an Evidence Alignment panel linking source evidence to candidate fields. On the right, D places a Shanghai route map with numbered stops beside an ordered itinerary with activity cards and editing controls. Below it, E displays two Add and two Replace alternative cards, with a selected alternative and tabs for time impact, field review, and evidence. The time-impact summary lists current and proposed travel time, travel change, arrival shift, visit duration, and affected stops. A confirmation control applies the selected modification.}
    \label{fig:overview}
    \vspace{-10pt}
\end{figure*}
\section{System Design and Implementation}
\label{sec:system}

In this section, we describe the design and implementation of DRIFT. DRIFT supports the progressive integration of UGC discoveries through three mechanisms: \textit{Interest Representation}, \textit{Spatial Projection}, and \textit{Plan Integration}. 

\subsection{System Overview}
\label{sec:system-overview}

\revised{Figure~\ref{fig:overview}} shows DRIFT's linked views. Travelers browse and select content in the \textit{Social Media View} (A), then review editable drafts and save selected candidates in the \textit{Capture View} (B). The \textit{Interest Representation View} (C) supports editing candidate information and inspecting field--evidence links through Evidence Alignment, \revised{with detailed evidence inspection and editing described in Section~\ref{sec:interest-representation}.} The \textit{Map \& Itinerary View} (D) presents the route alongside the current itinerary, providing context for the \textit{Spatial Projection View} (E) to generate provisional Add and Replace alternatives. Travelers can inspect changes in travel time, distance, and subsequent arrangements, alongside field and evidence comparisons, before applying or deferring a revision. Confirmed changes update the itinerary and route, providing the reference for subsequent discoveries and assessments.

\begin{figure}[t]
\centering
\includegraphics[width=0.45\textwidth]{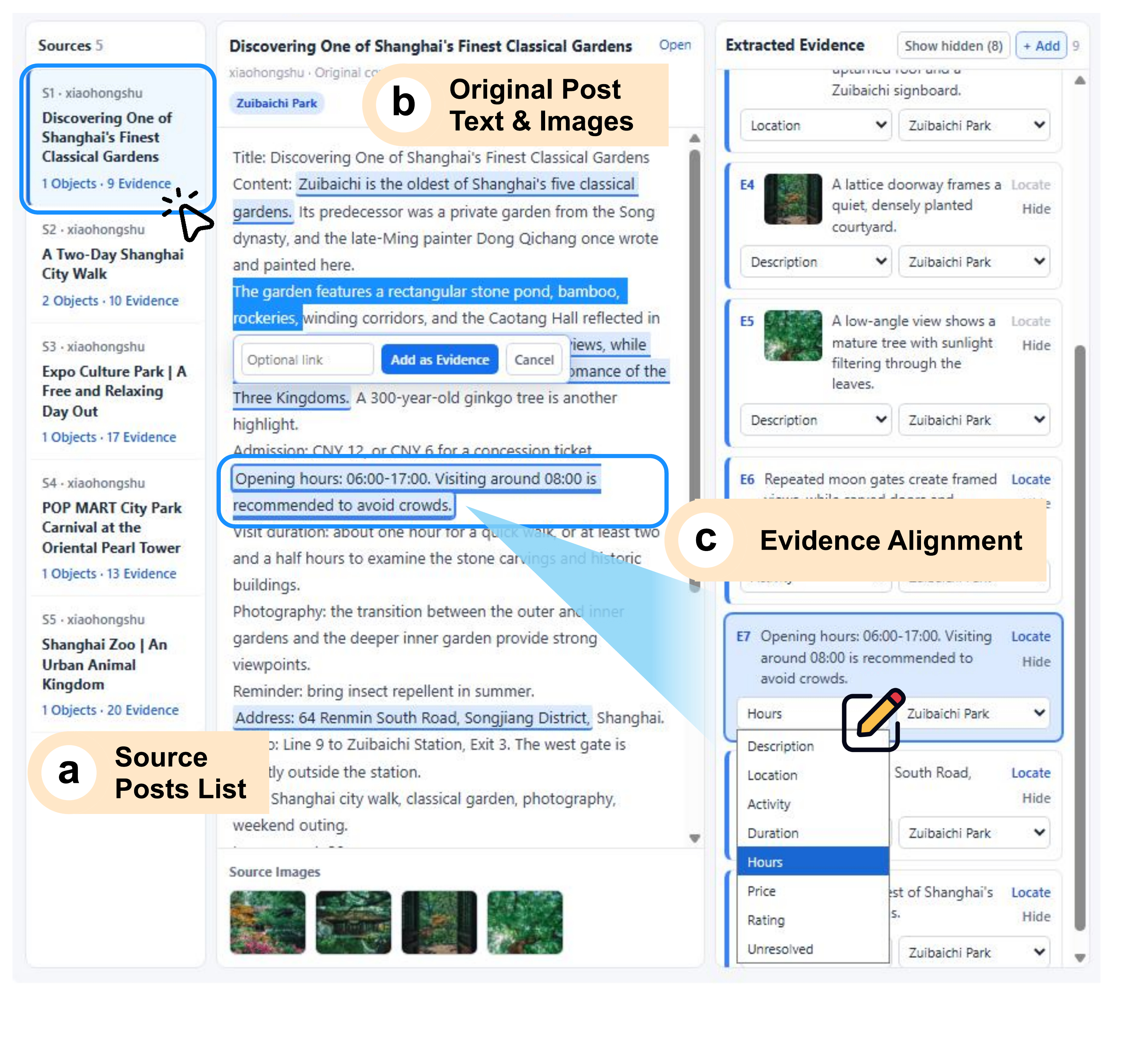}
\caption{The Evidence Workspace for inspecting and editing the evidence links shown in Figure~\ref{fig:overview}C. (a) The source list provides access to captured posts. (b) The selected post's original text and images remain available for checking and adding evidence. (c) Evidence items show their associated candidates and fields, allowing travelers to review and edit existing associations or add new evidence.}
\Description{A three-column Evidence Workspace with labeled callouts. Column a lists five source posts, with a post about Zuibaichi selected. Column b displays the selected post's original text and image thumbnails. Highlighted passages connect source content to evidence, and selected text exposes an Add as Evidence control for creating a new item. Column c lists existing text and image evidence with Locate and Hide controls and menus for their associated candidates and fields. An opening-hours item is highlighted, and its field menu is open with Hours selected. These controls support checking and editing existing evidence associations as well as adding evidence from the source content.}
\label{fig:evidence-workspace}
\end{figure}

\subsection{Interest Representation}
\label{sec:interest-representation}

\begin{figure}[t]
\centering
\includegraphics[width=0.4\textwidth]
{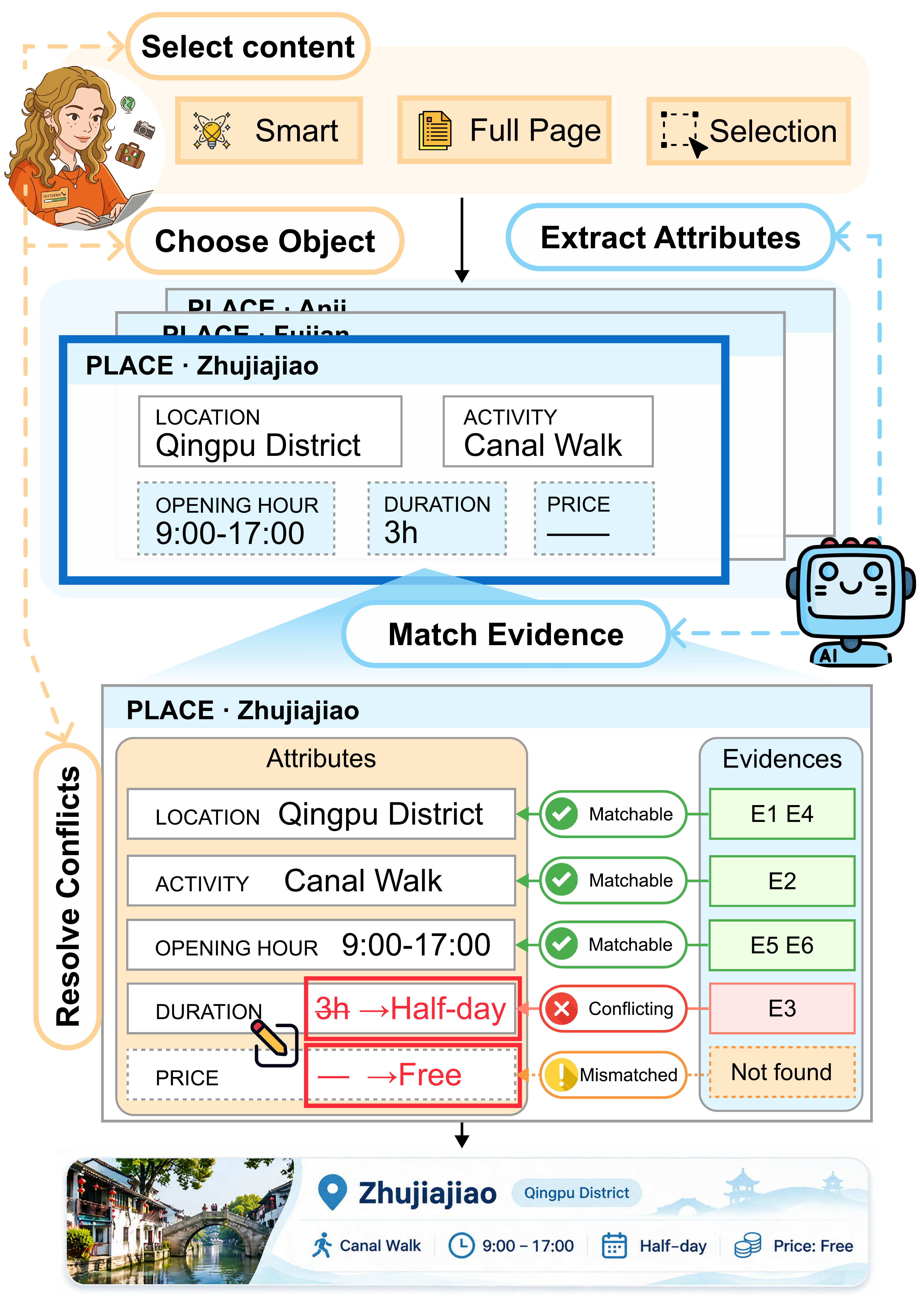}
\caption{\textbf{Interest Representation.} Travelers capture content through Smart, Full-page, or Selection Capture, then review and retain candidate drafts generated by the \revised{Quick Object Pass}. The Selected Evidence Pass links candidate fields to source evidence for inspection and editing. \revised{In this example, the traveler reviews conflicting duration information and selects ``Half-day'' as more accurate, then manually fills the missing price with ``Free,'' refining the candidate's planning information.}}
\Description{A top-to-bottom workflow illustrates Interest Representation using Zhujiajiao as an example. Orange dashed arrows indicate traveler actions: selecting content through Smart, Full Page, or Selection Capture, choosing an object, and resolving conflicts. Blue dashed arrows indicate AI attribute extraction and evidence matching. A stack of candidate drafts contains a selected Zhujiajiao card with location Qingpu District, activity Canal Walk, opening hours 9:00 to 17:00, duration 3 hours, and an empty price. Below, an alignment table places attributes on the left and evidence identifiers on the right. Green check marks labeled Matchable connect location to E1 and E4, activity to E2, and opening hours to E5 and E6. A red cross labeled Conflicting connects duration to E3. An orange warning labeled Mismatched connects the empty price to Not found. Highlighted edits and a hand icon show the traveler changing duration from 3 hours to Half-day and entering Free for the missing price. The final candidate card displays a destination photograph and the updated location, activity, opening hours, duration, and price.}

\label{fig}
\vspace{-10pt}
\end{figure}

Interest Representation organizes content that travelers find interesting while browsing into planning candidates linked to source evidence (\revised{DG1}). \revised{To keep capture and review responsive, DRIFT uses a two-stage process. The Quick Object Pass first generates editable candidate objects. Once travelers retain candidates of interest, the Selected Evidence Pass supplements them with text and image evidence in the background. Travelers can then inspect fields, resolve conflicts, and fill in missing information (Figure~\ref{fig}).}

\paragraph{Capturing content of interest.}
DRIFT provides three capture modes. \revised{Smart Capture uses platform-specific extractors for supported platforms such as Rednote and Ctrip. Full-page Capture retrieves the main content of other webpages. Selection Capture captures user-selected text or images, such as places mentioned in comments, and can also append content to an existing capture.} Each capture is saved as a \textit{Source} containing the content, platform, URL, and capture mode, allowing travelers to return to the original source during subsequent planning.

\paragraph{Constructing planning candidates.}
The Quick Object Pass identifies places and activities in the captured text and generates a separate candidate draft for each place, with initial fields such as name, location hints, activities, and estimated visit duration. Drafts from the same post remain linked to that source. Travelers can edit these model-generated values and retain candidates of interest. The system geocodes retained candidates for map and itinerary operations. \revised{When saving a candidate, it uses the place name and geographic location to check for an existing node. If a match is found, the new source and associated information are added to that candidate with their source links preserved. Otherwise, the system creates a new node. Incorrect locations or other details can be edited on the corresponding node. If saving fails, travelers can search for the place on the map and add it manually.}

\paragraph{Grounding candidate fields in evidence.}
Once travelers retain a candidate, the Selected Evidence Pass analyzes its source text and images in the background, extracts relevant Evidence, and links it to the corresponding fields. For example, opening hours can link to a time stated in the original text, while an activity can link to a relevant passage or image. \revised{A candidate can accumulate information from multiple sources, and each field can link to Evidence from more than one source, forming the chain:}
\[
\textit{Source} \rightarrow \textit{Evidence} \rightarrow \textit{Planning Candidate Field}.
\] Travelers can continue reviewing other candidates while this processing runs.

\paragraph{Inspecting and revising candidate fields.}
Evidence Alignment presents candidate fields alongside their source evidence. Travelers can select a field to inspect the corresponding text or images, or follow an Evidence item back to the original content. \revised{When evidence differs from an existing field value, the system presents the conflict for travelers to review and resolve. Model-generated values without matching evidence are marked as inferences, while missing values remain empty.} Travelers can edit fields and fill in missing information. \revised{The Evidence Workspace (Figure~\ref{fig:evidence-workspace}) supports detailed inspection and editing of the evidence associations shown in Figure~\ref{fig:overview}C. It presents sources, original text and images, and Evidence items side by side, allowing travelers to check and edit existing evidence and its candidate or field associations, or add new evidence from selected source passages.} The updated candidate retains its sources and evidence and can enter Spatial Projection to assess how it could fit into the itinerary.

\subsection{Spatial Projection}
\label{sec:spatial-projection}

Spatial Projection places a Planning Candidate within the spatial and temporal context of the current itinerary, allowing travelers to compare the consequences of different placements before modifying their plan (\revised{DG2}). Using the candidate's location, the current activity sequence, visit durations, and transportation mode, DRIFT generates temporary \textit{Projected Alternatives} that show possible itinerary changes and their estimated consequences (\revised{Figure~\ref{fig:overview}}, E).

\paragraph{Determining the projection scope.}
A projection can cover a multi-day travel plan, with routes and schedules calculated separately for each day. \revised{Each day starts from the previous day's last hotel, or its last stop if no hotel is present.} This location connects consecutive days, but the system does not jointly optimize across days.

\paragraph{Generating candidate placements.}
DRIFT generates candidate placements separately for \textit{Add} and \textit{Replace}. \revised{For Add, it considers insertion positions before the first stop, between adjacent stops, and after the last stop. It estimates detours using straight-line distances and shortlists up to three positions with the smallest detours. For Replace, it considers only unlocked stops and shortlists up to three positions with the smallest absolute change in straight-line distance.} The system then uses the routing service to calculate changes in travel time and distance relative to the current itinerary. \revised{Travelers can also specify an insertion position or a stop to replace. The system prioritizes the specified insertion position or evaluates only the selected stop for replacement. The resulting alternative is previewed first on the map so travelers can inspect how their intended arrangement would affect the current itinerary.} \revised{Add and Replace use separate shortlists and display quotas.} All alternatives are calculated using a temporary copy of the itinerary, leaving the current plan unchanged.

\paragraph{Generating the timeline and warnings.}
\revised{DRIFT builds an estimated timeline from the traveler's daily start time (09:00 by default), combining visit durations with travel times derived from the Amap (a mapping service providing geocoding and route planning). Visit durations initially use Quick Object Pass estimates based on place information and captured content. If later evidence conflicts with an estimate, the system retains the original value until the traveler confirms a change. For non-hotel stops with parsable opening hours, DRIFT checks the candidate and affected subsequent stops, flagging arrivals before opening, arrivals after closing, or visits that would end after closing.}

\paragraph{Selecting alternatives.}
\revised{Add and Replace use different selection criteria. For Add, DRIFT selects the positions with the least additional travel time and the shortest additional travel distance. If both identify the same position, it selects the next distinct position in distance order. For Replace, DRIFT prioritizes alternatives with shorter travel times, using travel distance to break ties. Each day displays at most two Add and two Replace alternatives.} Alternatives are grouped by day and can be filtered by operation.

\paragraph{Previewing projected consequences.}
Each Projected Alternative shows the operation, proposed placement, estimated visit time, changes in travel time and distance relative to the current itinerary, and any associated warnings. Selecting an alternative previews its estimated route on the map and schedule on the timeline. When considering replacement, travelers can use \textit{Field Comparison} to examine differences between the new and existing places' attributes and \textit{Evidence Comparison} to inspect their supporting source evidence (Figure~\ref{fig:usage-scenario}, c). Travelers can switch between alternatives or return to the candidate's Sources and Evidence to check information such as opening hours and reservation requirements. The current itinerary remains unchanged throughout the preview.

\subsection{Plan Integration}
\label{sec:plan-integration}

Plan Integration lets travelers decide which projected changes enter the current itinerary and which candidates remain for later consideration (\revised{DG3}). Travelers can apply a proposal, defer a candidate, or directly edit existing arrangements.

\paragraph{Applying a projected alternative.}
\revised{Travelers can compare arrangements through a place's Projection entry or first specify an insertion position or replacement target. For a specified operation, DRIFT previews the traveler's selected arrangement and its effects on the map.} After confirmation, Apply writes the Add or Replace operation to the corresponding day plan. The interface then shows the updated day's route and schedule for further inspection and planning.

\paragraph{Deferring a candidate.}
Selecting Defer leaves the itinerary unchanged and marks the candidate as deferred, preserving its Sources, Evidence, and traveler edits. Travelers can continue arranging other activities and project the candidate again against the updated itinerary. When the itinerary is unchanged and the cached projection remains valid, DRIFT reuses it to avoid regenerating alternatives.

\paragraph{Editing existing arrangements.}
\revised{Travelers can drag activities to reorder them within the same day} or remove activities from the itinerary. \revised{Both edits take effect immediately, and the interface displays the updated route without additional confirmation. Cross-day dragging is not supported.} Within each day-plan group, travelers can also select driving, public transit, or walking. The system updates the route and the corresponding estimated time and distance information. After an addition, replacement, or reorder takes effect, the updated itinerary becomes the reference for subsequent projections, allowing travelers to continue moving between discovery, assessment, and revision.

\subsection{Implementation}
\label{sec:implementation}

\textbf{Architecture and state persistence.} DRIFT consists of a React/TypeScript sidebar, a FastAPI backend, and a separate SQLite database for each workspace. Smart Capture uses dedicated extractors to obtain structured text from Rednote and Ctrip, while Full-page Capture uses Readability and Turndown to parse other webpages into Markdown. \revised{The sidebar sends captured text, titles, source URLs, and image URLs to the backend to generate editable candidate drafts. When travelers retain a candidate, the system stores it as a node containing place attributes, source content, and planning information, including field values, Evidence, constraints, and field states.} Typed edges connect candidates to day plans. The system also stores activity order, itinerary-specific overrides, and change logs to support planning across sessions.

\textbf{Candidate extraction and evidence enrichment.} \revised{The Quick Object Pass uses DeepSeek V4.1 Flash to generate editable candidate drafts from captured text. Once users retain a candidate, the system saves it and obtains its location through Amap geocoding~\cite{gaodeMaps2026}, using a fallback geocoder if needed.} Coordinates are normalized to GCJ-02. \revised{In the second stage, the Selected Evidence Pass uses the same model in separate text and image calls to associate supporting Evidence with candidate fields. Both calls run in the background. The corresponding prompts are provided in Appendix~\ref{app:interest-representation-prompts}.}

\textbf{Projection computation and itinerary updates.} The system reads the target day plan and its starting location, then generates and selects Add or Replace alternatives as described in Section~\ref{sec:spatial-projection}. \revised{To limit routing overhead and shorten the wait for alternatives, each alternative uses one complete Amap route request to obtain total travel time, the route polyline, and route steps. The system accumulates step durations and splits them at stop locations along the polyline to estimate travel time between adjacent stops. Combined with visit durations, these estimates determine arrival and departure times and support opening-hours warnings. When route data, steps, or stop matching are unavailable, the system estimates travel time for affected segments at 3 minutes per kilometer of straight-line distance.} The current itinerary remains unchanged while travelers inspect alternatives. \revised{On confirmation, the backend checks the day-plan version, writes the selected change to that day's activity order, synchronizes spatial edges, and updates the route and interface.}

\subsection{Usage Scenario}
\label{sec:usage-scenario-zuibaichi}

\begin{figure*}[t]
    \centering
    \includegraphics[width=\textwidth]
    {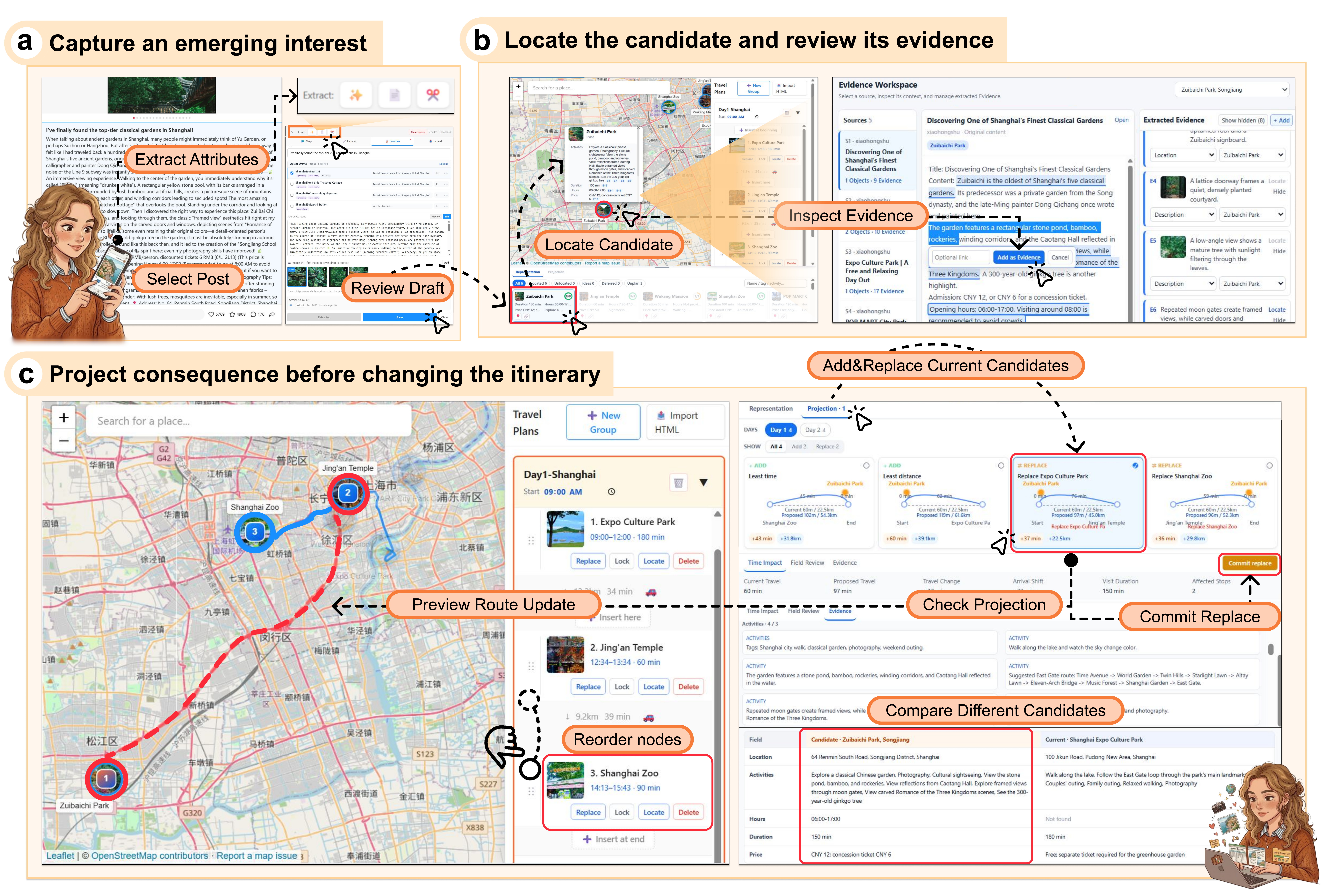}
        \caption{A usage scenario of DRIFT for incorporating an emerging
interest into an existing itinerary. (a) Alice selects content from the post, reviews the extracted fields, and saves Zuibaichi as an editable candidate rather than immediately adding it to the itinerary. (b) She locates the candidate relative to existing stops, inspects its source-linked evidence, and links a selected passage as additional evidence. (c) DRIFT projects add and replace alternatives, visualizes their route consequences, and compares Zuibaichi with the affected itinerary item. Only after Alice commits to a replacement does DRIFT update the itinerary, which she can then reorder within the same day. Map data © OpenStreetMap contributors (\url{https://www.openstreetmap.org/copyright}).}
    \Description{Three annotated panels illustrate incorporating Zuibaichi into an existing Shanghai itinerary. Panels a and b occupy the top row, and panel c spans the bottom. Orange callouts and dashed arrows connect the interaction steps. Panel a shows selecting a social media post, extracting attributes, and reviewing an editable candidate draft. Panel b shows locating the candidate relative to existing stops on a map and inspecting its evidence in the Evidence Workspace. The workspace contains a source list, original text with a highlighted passage, and extracted text and image evidence. Panel c shows a large map and itinerary list on the left, with Add and Replace alternatives and candidate comparisons on the right. A selected replacement card is outlined in red. Numbered map markers identify the stops, and blue and red route lines illustrate the route change. Callouts identify previewing the route update, checking the projection, comparing the candidate with the existing itinerary item, and confirming the replacement. A final callout and hand icon indicate dragging an itinerary card to reorder activities within the same day.}

    \label{fig:usage-scenario}
\end{figure*}

Alice is planning a one-day visit to Shanghai. She has assembled a tentative itinerary containing Shanghai Expo Culture Park, Jing'an Temple, and Shanghai Zoo, but continues browsing Rednote for ideas. When she encounters a post about Zuibaichi, its photographs and description spark her interest in the classical garden. In her usual workflow, Alice would save the post or copy the place name into a map, then move among the post, map, and itinerary to recall why she selected it and determine what would need to change. Asking a planning agent to regenerate the itinerary could incorporate the place, but would make the proposed change harder to distinguish from the resulting plan. Alice instead uses DRIFT to preserve the discovery, examine its relationship to her current itinerary, and review possible revisions before accepting one.

\textbf{Capturing Zuibaichi as a candidate.} Alice selects the relevant Rednote content and extracts its attributes rather than immediately adding Zuibaichi to the itinerary or saving only its name (Figure~\ref{fig:usage-scenario}, a). DRIFT creates an editable candidate draft with initial place and activity information. Alice checks the draft against the post, then saves Zuibaichi as a source-linked Planning Candidate. She can continue considering the garden without treating her initial interest as a decision to visit.

\textbf{Locating the candidate and reviewing its evidence.} Alice views Zuibaichi alongside her existing stops on the map to assess its spatial relationship to the current itinerary (Figure~\ref{fig:usage-scenario}, b). The overview shows that \revised{the garden lies southwest of the existing stops, making the additional travel apparent.} She needs to judge both its appeal and whether the experience justifies the extra travel. In the \textsc{Evidence Workspace}, Alice inspects the text and image evidence linked to candidate fields and returns to the original post to check the information. \revised{She selects a relevant passage and uses \textsc{Add as Evidence} to attach it to the candidate for subsequent comparison.}

\textbf{Projecting and comparing possible changes.} Alice uses Spatial Projection to inspect \revised{two Add and two Replace alternatives} relative to her current itinerary, which remains unchanged (Figure~\ref{fig:usage-scenario}, c). The Add alternatives preserve all existing stops but produce substantial detours. The Replace alternatives show which stop would be removed and how the route would change. \revised{Selecting an alternative lets Alice preview its route on the map and inspect effects such as changes in travel time.} She considers replacing Shanghai Expo Culture Park more manageable because it preserves the number of activities without adding another stop to an already full day. The comparison also extends beyond route length: Alice uses \textsc{Evidence Comparison} to inspect the supporting sources for both places and \textsc{Field Comparison} to compare their activities, opening hours, visit durations, and prices. Zuibaichi offers the classical-garden experience that prompted her interest, whereas Shanghai Expo Culture Park fits the existing route more conveniently. \revised{DRIFT estimates that the replacement would add approximately \textbf{37 minutes} and \textbf{22.5 km}, increasing total travel time from 60 to 97 minutes.} This information helps Alice weigh her interest in the garden against the additional travel before confirming the replacement.

\textbf{Accepting and refining the revision.} DRIFT applies the change only after Alice confirms the alternative. After deciding that the garden is worth the additional travel, she selects \textsc{Commit Replace}. DRIFT inserts Zuibaichi, removes Shanghai Expo Culture Park, and updates the itinerary. Alice then checks the activity sequence and \revised{drags activity cards within the same day to refine their order} (Figure~\ref{fig:usage-scenario}, c).

Alice finishes with an itinerary that includes the experience that interested her without simply adding another destination or regenerating the entire day. She can trace Zuibaichi back to the original post, understand the evidence behind its planning attributes, identify which arrangements changed, and account for the additional travel she accepted. The discovery becomes part of the itinerary through inspection and deliberate revision rather than an immediate conversion from online content to a confirmed plan.

\section{User Evaluation}
\label{sec:user-study}

We conducted a within-subjects laboratory study with 12 participants comparing DRIFT with a baseline tool configuration for revising existing itineraries using self-selected social-media content. We asked three research questions:

\textbf{RQ1---Discovery Representation:} How does DRIFT help travelers turn self-selected UGC into planning candidates with inspectable information and traceable sources?

\textbf{RQ2---Plan-Relative Assessment:} How do travelers use DRIFT to assess alternative arrangements and their effects on the current itinerary before committing to a change?

\textbf{RQ3---Incremental Plan Revision:} How does DRIFT support deferring and revisiting decisions while maintaining control over successive itinerary revisions?

\subsection{Participants}

\revised{We recruited 12 participants through social media} (6 women and 6 men; aged 21--26 years, $M=23.25$, $SD=1.36$). All had led or substantially contributed to travel planning in the previous year: four had planned 1--2 trips, five had planned 3--5, and three had planned more than five. All regularly used Rednote to obtain travel information; eight also regularly used Dianping, and eight used travel-service platforms such as Ctrip. Participants were unfamiliar with both study destinations, Wanrong, Shanxi, and Jixi, Anhui. \revised{Further participant characteristics and condition assignments are provided in Table~\ref{tab:participant-assignment} in Appendix~\ref{app:study-participants}. All participants provided informed consent and received US\$8 each as compensation for their time.} Based on institutional policy, our study qualified for exemption from ethics review because it involved minimal risk and collected no sensitive data.

\subsection{Study Design and Conditions}

We conducted a within-subjects evaluation in which each participant revised two-day itineraries for Wanrong and Jixi, one using the Baseline and the other using DRIFT. Condition order and destination--condition pairings were counterbalanced across four sequences, with three participants per sequence (Appendix~\ref{app:study-participants}).

\paragraph{Baseline condition.}
\revised{Participants browsed travel information on Rednote, Ctrip, and Dianping and used a DeepSeek V4.1 Flash conversational assistant and Amap to support planning. A notebook allowed them to save screenshots and links, record discoveries, and edit the prefilled itinerary. The interface layout matched DRIFT, with social media on the left and the map and conversational assistant on the right. Participants could use each tool as needed.}

\paragraph{DRIFT condition.}
\revised{Participants used the DRIFT system with the same social-media platforms, DeepSeek V4.1 Flash model, and Amap service as in the Baseline condition.}

\subsection{Tasks and Procedure}

\revised{We used Qwen Travel Agent to generate an initial two-day itinerary for each destination, then manually adjusted the itineraries to make them comparable in information content and planning complexity. Each itinerary included five attractions (three on Day 1 and two on Day 2) and three recommended hotels. The complete itineraries are provided in the supplementary materials.}
Each session lasted approximately 80 minutes: introduction and practice (15 minutes), two planning tasks (40 minutes), and a questionnaire and semi-structured interview (25 minutes). Participants could take a break between tasks.

\revised{In each 20-minute task, participants browsed social media and searched for information as they normally would, making at least one change they wished to adopt by adding, removing, or replacing a place. Participants were not required to retain particular activities or follow a fixed sequence of edits and could continue adjusting the itinerary according to their interests.} We recorded their first change, after which they continued refining their plans until submission at the end of the task. \revised{After completing both tasks, participants completed a questionnaire and took part in a semi-structured interview to evaluate their experiences with the two workflows.}

\subsection{Data Collection and Analysis}

\textbf{Questionnaire and statistical analysis.} After completing both tasks, participants evaluated each workflow. \revised{We used ten study-specific seven-point questionnaire items to assess discovery representation, plan-relative assessment, and incremental revision.} We also measured satisfaction with the final itinerary. \revised{The complete questionnaire and response anchors are provided in Appendix~\ref{app:questionnaire}.} We also measured perceived workload using NASA-TLX~\cite{hart1988development}, assessed system usability using SUS~\cite{brooke1996sus}, \revised{and collected satisfaction ratings for the DRIFT components participants had used.} \revised{Paired comparisons used two-sided exact Wilcoxon signed-rank tests~\cite{wilcoxon1945individual}, with Holm correction~\cite{holm1979simple} applied separately to the ten RQ items and the six NASA-TLX dimensions.} We report means, standard deviations, and $p$-values, with Holm-adjusted $p$-values for the RQ items and NASA-TLX dimensions. \revised{Full descriptive statistics, confidence intervals for paired mean differences, Wilcoxon test statistics, exact and Holm-adjusted $p$-values, and paired effect sizes ($d_z$) for Q1--Q10 are provided in Appendix~\ref{app:questionnaire-results}.} SUS scores were calculated using the standard procedure.

\begin{figure}
    \centering
    \includegraphics[width=0.45\textwidth]{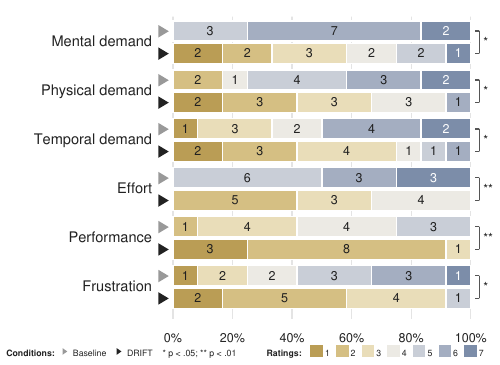}
    \caption{Distributions of NASA-TLX ratings for the Baseline and DRIFT ($N=12$). Numbers within segments indicate participant counts. Ratings use seven-point scales; lower scores indicate lower workload or better self-rated performance (1 = very good, 7 = very poor for performance). Asterisks denote Holm-adjusted significance across the six paired comparisons ($^{*}p<.05$, $^{**}p<.01$).}
    \label{fig:NASA}
    \Description{Stacked rating distributions for six NASA-TLX dimensions in the Baseline and DRIFT conditions. DRIFT ratings are lower across all six dimensions, including the performance item, where lower scores indicate better performance.}
\end{figure}

\textbf{Behavioral and artifact analysis.} We analyzed interaction logs, task recordings, and itinerary artifacts to compare time to the first revision, retained source links, and newly added places across conditions. \revised{For DRIFT, we linked candidate, projection, commitment, and itinerary records to examine component use, successive revisions, and the reassessment of deferred candidates. We counted successful projection requests across both entry types and distinguished Apply actions by entry. Defer indicates setting aside a proposed change while keeping the candidate for later consideration. Event definitions appear in Appendix~\ref{app:behavior-definitions}. To assess evidence-link accuracy, we compared evidence linked to structured fields with the original content and classified it as directly usable field values, relevant supplementary information, or clear field-semantic errors.}

\textbf{Qualitative analysis.} We conducted thematic analysis~\cite{braun2006thematic} of interviews, open-ended responses, and observation records, identifying common patterns and differences in information assessment, alternative evaluation, and revision control across the three RQs. Two researchers independently coded the materials, resolved differences through discussion, and jointly developed themes. \revised{We related these findings to behavioral sequences and itinerary changes to explain how components contributed to specific decisions and to identify difficulties in use.}

\section{Findings}
We first report overall workflow outcomes and user experience. We then address the three research questions by combining questionnaire ratings, interaction logs, and interviews to examine how participants represented discoveries, assessed their effects on the itinerary, and revised their plans over time.
\label{sec:user-study-results}

\subsection{Overall Workflow Outcomes and User Experience}

Compared with the Baseline, participants retained more source links, reported greater satisfaction with their final itineraries, and experienced lower perceived workload with DRIFT.

\textbf{Workflow outcomes and itinerary satisfaction.} \revised{Final itineraries retained more source links with DRIFT than with the Baseline ($M=4.3$ vs.\ $1.7$; $p=.002$). Mean time to the first itinerary change was 7.2 minutes with DRIFT and 8.3 minutes with the Baseline ($p=.266$), and the final itineraries contained an average of 4.2 and 3.2 newly incorporated places, respectively ($p=.090$). Participants were more satisfied with the itineraries they revised using DRIFT ($M=6.50$, $SD=0.52$) than with those revised using the Baseline ($M=4.42$, $SD=0.67$; $p=.0005$). All 12 participants rated their final itinerary more highly in the DRIFT condition.}

\textbf{Perceived workload and system usability.} \revised{As shown in Figure~\ref{fig:NASA}, NASA-TLX ratings~\cite{hart1988development} indicated lower mental demand ($M=3.33$ vs.\ $5.92$), physical demand ($M=2.92$ vs.\ $5.00$), temporal demand ($M=2.92$ vs.\ $4.67$), effort ($M=2.92$ vs.\ $5.75$), and frustration ($M=2.42$ vs.\ $4.58$) with DRIFT than with the Baseline. Participants also reported better performance ($M=1.83$ vs.\ $3.75$; lower scores indicate better performance). Differences across all six dimensions were significant after Holm correction (all $p_{\mathrm{Holm}}<.05$). SUS scores indicated good perceived usability for DRIFT ($M=79.0$, $SD=15.5$, 95\% CI $[69.1,88.8]$). The confidence interval lay entirely above the commonly used average benchmark of 68~\cite{sauro2013tenthingssus}. }

\subsection{Representing Discoveries and Retaining Sources (RQ1)}

Participants turned discoveries in posts into candidates they could screen, while retaining source context for checking information and revisiting their choices.

\begin{figure*}[t]
    \centering
    \includegraphics[width=\textwidth]{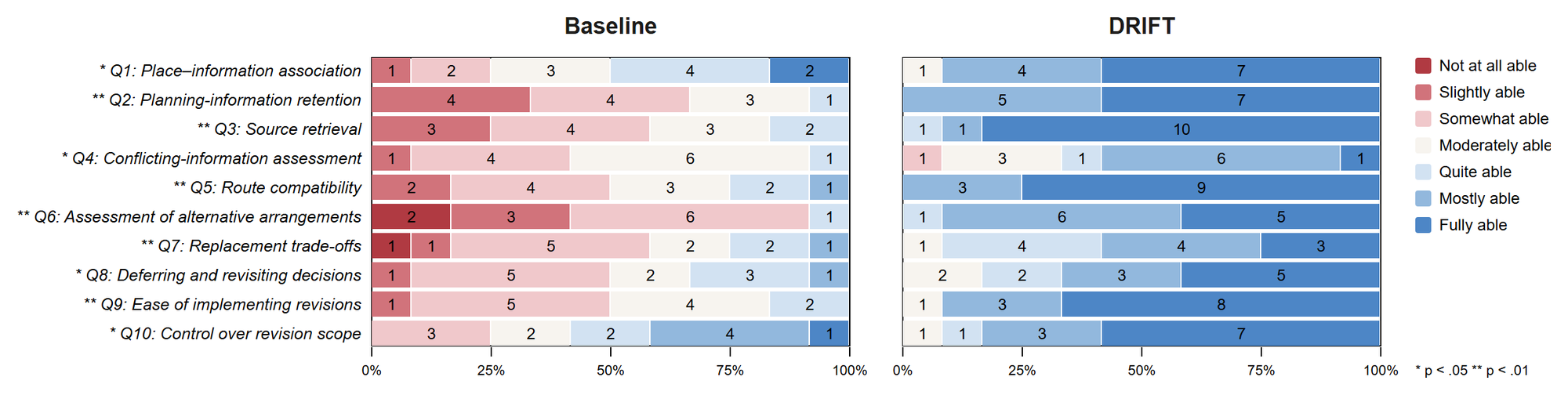}
    \caption{Questionnaire response distributions for Baseline (left) and DRIFT (right), with 12 participants per condition. Items cover discovery representation (Q1--Q4), plan-relative assessment (Q5--Q7), and incremental revision (Q8--Q10). Segment widths show percentages, and numbers show participant counts. Seven-point ratings range from not at all able to fully able, except Q9, which ranges from not at all easy to very easy. Asterisks indicate Holm-adjusted significance across the ten paired Wilcoxon comparisons ($^{*}p<.05$, $^{**}p<.01$).}
    \label{fig:user-study-results}
    \Description{Two side-by-side panels contain horizontal stacked bars for ten questionnaire items, with Baseline on the left and DRIFT on the right. The items assess place-information association, planning-information retention, source retrieval, conflicting-information assessment, route compatibility, assessment of alternative arrangements, replacement trade-offs, deferring and revisiting decisions, ease of implementing revisions, and control over revision scope. Each bar spans 0 to 100 percent. Segments show seven response levels ordered from left to right, colored from red for not at all able through pale gray for moderately able to dark blue for fully able. For Q9, the endpoints are not at all easy and very easy. Numbers within segments indicate participant counts. DRIFT responses are concentrated toward the higher response levels across all ten items. Asterisks beside the item labels indicate significant paired differences after Holm correction: Q1, Q4, Q8, and Q10 have one asterisk for p less than .05; Q2, Q3, Q5, Q6, Q7, and Q9 have two for p less than .01.}

    \vspace{-10pt}
\end{figure*}

\textbf{Turning posts into candidates for further consideration.} \revised{Participants rated DRIFT more highly for associating information with places (Q1: $M=6.42$ vs.\ $4.50$, $p_{\mathrm{Holm}}=.0156$) and retaining planning information (Q2: $M=6.58$ vs.\ $3.08$, $p_{\mathrm{Holm}}=.0049$; Figure~\ref{fig:user-study-results}). All 12 participants used Capture, completing 61 extractions and 57 unique saves; 4 extractions were not followed by a save. Of the 57 saves, 42 came from Rednote, 9 from Ctrip, and 6 from Dianping. Smart/Full accounted for 54 saves, including 1 supplemented by Select; 3 used Select alone, including captures of places mentioned in comments. Median latency was 3.56 seconds per extraction request, which could return multiple places, and 4.09 seconds per save request from clicking Save to persistence.When processing was quick, participants typically waited for it to finish. When it took longer, they continued browsing posts and returned later to check the results. The saves produced 86 new candidates, of which 67 were opened for inspection.Source/Capture received high satisfaction ratings ($M=6.50$, $SD=0.80$).} Participants described shifting from collecting individual details to screening extracted candidates. P07 extracted multiple places from a post and then removed distant ones using the map. P08 valued obtaining places with less post reading, while P10 appreciated the consolidated opening-hour and price information. Candidate organization still mattered: P03 found that presenting an attraction and its internal sights as peers cluttered the candidate list and wanted their hierarchy preserved.

\textbf{Retaining sources for revisiting and explaining choices.} \revised{Participants reported greater ability to retrieve the original posts informing additions or replacements (Q3: $M=6.75$ vs.\ $3.33$, $p_{\mathrm{Holm}}=.0068$). Of the 48 new candidates in the final itineraries, 45 retained source associations (93.8\%).} The remaining three were added through map search after saving failed and did not retain their source links. P01 valued avoiding the difficulty of finding a previously viewed post, and P12 appreciated not having to save links separately in platform collections. P04 felt the links made it easier to revisit ``the sources behind these judgments,'' while P12 anticipated using the retained information to recall planning decisions and explain them to companions. Source associations thus preserved access to the context of a discovery beyond its initial capture.

\textbf{Inspecting extracted evidence and judging source disagreements.} \revised{Participants rated their ability to identify and judge conflicting information more highly with DRIFT (Q4: $M=5.25$ vs.\ $3.58$, $p_{\mathrm{Holm}}=.0234$) and gave Evidence Alignment high ratings ($M=6.60$, $SD=0.70$). A manual audit of 112 evidence entries linked to structured fields found 48 directly usable as field values (42.9\%, such as a CNY~20 admission fee, opening hours of 8:00--18:00, or a specific village address), 60 providing related supplementary information (53.6\%, such as relative location, transportation and parking, or perceived expense), and four with clear field-semantic errors (3.6\%). For example, travel time from the county center to Houtu Temple (approximately 40 minutes) was linked to visit duration. The linked evidence included both direct field values and contextual information, alongside a small number of field-matching errors. During P02's and P04's tasks, the system identified and displayed two conflicting location descriptions for Yanyu Jiangnan Huicai (Longchuan Scenic Area branch): one placed it in the center of the scenic area, while the other placed it outside near the red Hongqiao bridge and noted that re-entry required a ticket check. Both participants then consulted the corresponding sources and edited the candidate information.}

\subsection{Assessing Alternatives Against the Current Itinerary (RQ2)}

A candidate’s fit depended on trade-offs between personal interests and existing arrangements, which revision previews made inspectable before commitment.

\begin{figure*}[t]
    \centering
    \includegraphics[width=\textwidth]{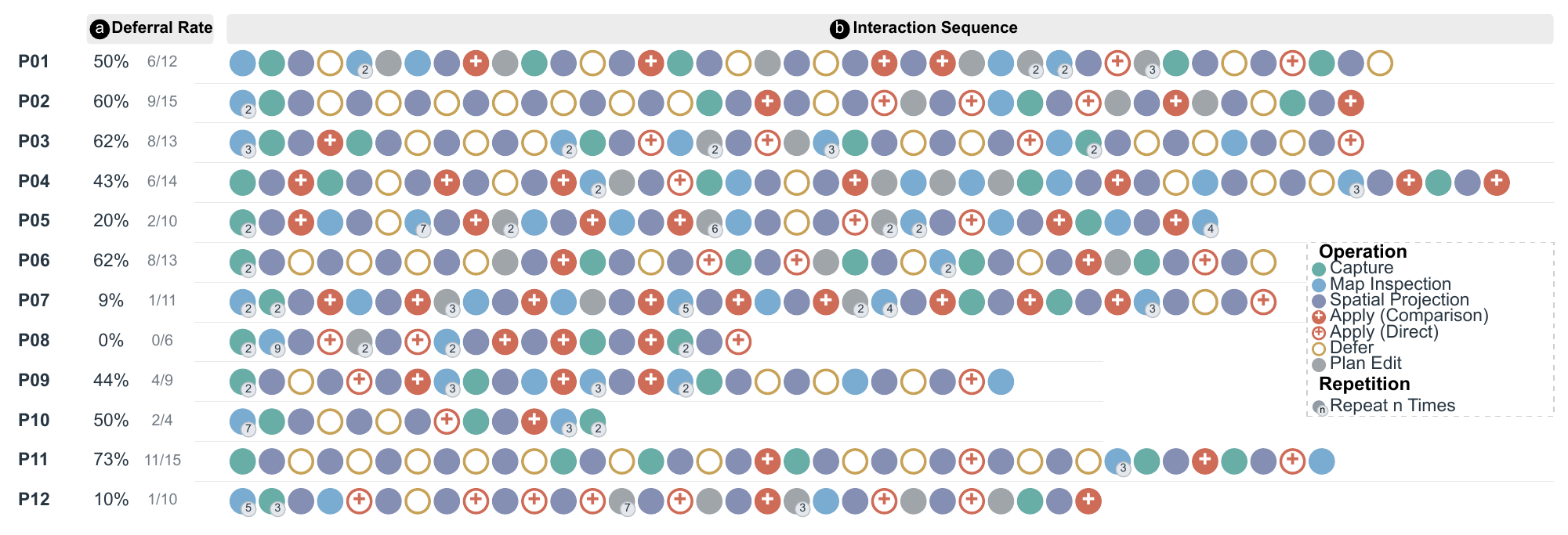}
    \caption{DRIFT interaction patterns across 12 participants. Each row represents one participant. (a) Defer events divided by successful projections, shown as a percentage and a count ratio. (b) Actions in chronological order. Map inspection includes place-marker and route-display clicks. Consecutive identical actions are merged, with numbered badges indicating repetition counts. Horizontal position indicates action order, not elapsed time.}
    \label{fig:drift-action-sequences}
    \Description{Twelve rows, labeled P01 through P12, combine deferral rates on the left with interaction sequences on the right. Deferral rates range from 0 percent for P08, with 0 of 6 successful projections deferred, to 73 percent for P11, with 11 of 15 deferred. Each sequence reads from left to right. Teal circles indicate Capture, light blue circles indicate Map Inspection, and purple circles indicate Spatial Projection. Red circles with white plus signs indicate Apply through the comparison entry; white circles with red outlines and plus signs indicate Apply through the direct entry. White circles with gold outlines indicate Defer, and gray circles indicate Plan Edit. Small numbered badges indicate consecutive repetitions of the same action. Capture, projection, commitment, deferral, and editing recur at different points across the rows, showing varied patterns of exploration and revision. Horizontal position encodes action order rather than elapsed time.}
\end{figure*}

\textbf{Candidate fit emerged through relationships with existing arrangements.} \revised{Participants reported greater ability to judge route compatibility with DRIFT (Q5: $M=6.75$ vs.\ $3.67$, $p_{\mathrm{Holm}}=.0049$; Figure~\ref{fig:user-study-results}). Figure~\ref{fig:drift-action-sequences} shows different assessment strategies. Participants exhibiting \emph{spatial exploration} (P08, P10, P12) concentrated map actions before their first projection, whereas those emphasizing \emph{comparison of alternatives} (P04, P05, P07) more often committed revisions through the place-level Projection entry. These labels describe overlapping strategies within the observed tasks.} Interviews clarified how spatial information informed these judgments. P07 used the map to exclude distant candidates, P04 used numbered markers to assess activity order and route continuity, and P12 checked whether daily routes involved detours. The map helped participants relate discoveries to existing activities, connecting place selection with itinerary arrangement.

\textbf{Overviews and details supported different levels of inspection.} \revised{Participants rated their ability to compare the effects of alternative arrangements more highly with DRIFT (Q6: $M=6.33$ vs.\ $2.58$, $p_{\mathrm{Holm}}=.0049$). All participants used Spatial Projection, generating 132 successful projections, and rated it positively ($M=6.25$, $SD=0.75$). These included 88 requests from the comparison entry and 44 from a specified insertion or replacement entry; both presented a projection before commitment. Each successful request was counted once, including repeated requests for the same candidate. Projection requests returned in a median of 1.67~s, with 90\% returning within 4.19~s. Side-by-side thumbnails presented route and time summaries alongside the selected option, supporting overview-level inspection without requiring users to open every alternative.} Participants focused on how a change would affect arrangements already in place. P04 valued seeing an addition's or replacement's effects on total time and travel distance, while P05 described previewing these effects before deciding whether to add or replace. Spatial Projection made a discovery actionable as a proposed itinerary change whose consequences could be inspected before commitment.

\textbf{Comparing alternatives translated interest into a concrete revision.} \revised{Participants reported greater ability to assess replacement trade-offs with DRIFT (Q7: $M=5.75$ vs.\ $3.50$, $p_{\mathrm{Holm}}=.0098$). Satisfaction with Field Comparison and Evidence Comparison was high ($M=6.38$, $SD=0.74$; $M=6.43$, $SD=0.79$, respectively).} P02 appreciated comparison during replacement, and P11 considered budget, ratings, location, visit duration, and opening hours sufficient for their main concerns. \revised{P05's decision illustrated how personal interest and itinerary consequences jointly informed revision. After discovering the Wanzhe Tianlu scenic road in Jixi, P05 became more interested in it than in the previously scheduled Shangzhuang Ancient Town. The two lay in opposite directions, making it costly in time and distance to retain both. After inspecting Add and Replace alternatives, P05 replaced the ancient town with the scenic road. Previewing supported a decision about how a discovery should change the existing itinerary, bringing the new interest and an earlier choice into the same assessment.}

\subsection{Moving Between Consideration and Incremental Revision (RQ3)}

Participants continued exploring after committing changes and reassessed deferred candidates as their itineraries evolved, interleaving discovery and revision.

\textbf{Exploration continued after commitment.} \revised{Participants found it easier to implement a decided change with DRIFT (Q9: $M=6.50$ vs.\ $3.58$, $p_{\mathrm{Holm}}=.0068$). All participants made at least two successful commitments, totaling 74, and continued saving new content after their first commitment. The recurring Capture, Spatial Projection, and Apply actions in Figure~\ref{fig:drift-action-sequences} show exploration and revision interleaving throughout the task. Each revised itinerary became the context for subsequent discoveries and assessments.}

\textbf{Deferral kept candidates available for reassessment as the itinerary changed.} \revised{Participants reported greater ability to continue planning and return to undecided places with DRIFT (Q8: $M=5.92$ vs.\ $3.83$, $p_{\mathrm{Holm}}=.0234$). The 132 projections included 58 Defer events (43.9\%). Across the 36 candidates involved, 23 were subsequently projected again and 19 were subsequently committed. Figure~\ref{fig:drift-action-sequences} also shows different decision rhythms: P06 and P11 exhibited \emph{deferred assessment}, with repeated projections that were not immediately applied before their first commitment, while P08 had no Defer actions. P01 initially deferred Jishan Qinglong Temple because adding it would make the itinerary too rushed. Further browsing led P01 to regard Li Family Courtyard as potentially too commercialized and too far away. P01 removed it, then generated another projection for Qinglong Temple and added it to the plan. Defer preserved an appealing candidate that did not initially fit, allowing it to be reassessed after existing arrangements changed. P04 similarly wanted to retain places requiring another look, and P11 described deferring candidates for later review.}

\textbf{Participants moved between proposal support and direct arrangement.} \revised{Of the 74 commitments, 43 came through the place-level Projection entry and 31 through direct insertion or replacement; every participant used both. Participants rated the Apply, Defer, and Reorder component group positively ($M=6.42$, $SD=0.79$). Figure~\ref{fig:drift-action-sequences} shows different emphases: P07 and P04 committed more often through the place-level Projection entry, whereas P03 and P12 favored \emph{direct arrangement}. P12 used \textit{Add (Direct)} when suggested placements did not match their intentions and reordered activities ten times. P05 explicitly distinguished previewing when a decision remained open from adding directly once the placement was clear. Participants also rated control over revision scope more highly with DRIFT (Q10: $M=6.33$ vs.\ $4.83$, $p_{\mathrm{Holm}}=.0234$), making 30 reorderings with actual movement and 23 itinerary-item deletions.} P09 and P05 valued changing part of a plan while retaining arrangements they were already satisfied with. These practices suggest that DRIFT accommodated different levels of decision readiness: participants could use alternatives to form a decision, directly implement an intended arrangement, and control which changes entered the current plan.
\section{Discussion}
\label{sec}

Drawing on our findings, we discuss three design implications: preserving candidates and context for reconsideration, supporting consequence assessment for suggested and user-specified changes, and adapting assistance to users’ planning needs.

\subsection{Preserving Candidates and Context for Reconsideration}

Participants retained more candidates than they incorporated and continued discovering places after revising their itineraries. The deferral and reassessment episodes in Section~\ref{sec:user-study-results} show that a candidate could remain appealing even when it did not fit the current arrangement. \revised{Candidates therefore represent unfinished planning decisions whose suitability can change as the itinerary evolves.} Systems supporting continued discovery should preserve these candidates across revisions, allowing users to reconsider them against the updated plan.

This extends progressive formalization by preserving a discovery's provisional role as it gains planning structure~\cite{shipmaniii1999formality}. Source associations retain the context needed to interpret that structure, complementing analytic provenance research~\cite{xu2015analytic,nguyen2016sensemap}. \revised{Supporting reconsideration requires keeping both the candidate and its underlying context accessible}, so that users can recover what attracted them and inspect relevant information when returning to a decision.

\subsection{Supporting Consequence Assessment for Suggested and User-Specified Changes}

Integrating a discovery requires weighing its appeal against its effects on existing arrangements. PlaceWeave combines source evidence, spatial exploration, and route planning to support place understanding and itinerary composition~\cite{gao2026placeweave}. \revised{DRIFT makes a provisional change relative to the current itinerary an explicit object of assessment, exposing affected activities and changes in travel time and distance before commitment. The replacement decision in our findings suggests that recommendations should present the experience gained alongside the arrangements affected and the costs involved.} This principle may also inform scheduling and project planning, where introducing an activity or task can affect existing commitments.

The behavioral analysis also showed that users sometimes compared alternatives to form a decision and sometimes had a specific arrangement in mind. \revised{Alternative generation and consequence assessment should therefore be available independently}: systems can propose comparable arrangements while also allowing users to specify a change and inspect its effects. This supports movement from exploration toward a clearer intention without requiring every revision to follow the same recommendation pathway.

\subsection{Adapting Assistance to Users' Planning Needs}

Lower perceived workload did not imply that participants wanted to delegate the entire planning process. They continued selecting places, correcting information, and adjusting arrangements, but differed in their needs for detail: some prioritized assembling the itinerary and checking sources later, while others preferred concise information. Building on mixed-initiative research~\cite{horvitz1999principles}, \revised{systems should allow review depth to vary with the current decision}: concise overviews can support initial screening, while changes affecting existing arrangements call for accessible consequences and evidence, with users deciding when to inspect them.

Participants also wanted nearby dining, accommodation, or budget-matched suggestions after establishing a main route. \revised{Proactive assistance should therefore build on arrangements users have already established, addressing local gaps while preserving the parts they wish to retain.} Future work could explore user-triggered or user-confirmed local recommendations and examine whether they reduce search effort without interrupting planning with irrelevant suggestions.

\subsection{Limitations and Future Work}

\textbf{Preserving Decision Context.} DRIFT retains candidates, sources, and field evidence but does not explicitly record deferral reasons or previously considered arrangements. Longer-term planning may require support for recovering and updating this decision context. Research on inspectable intent specifications, conflict detection, and local revision provides a basis for maintaining evolving planning memory~\cite{vaithilingam2025semantic}. \revised{Future work could combine candidate summaries, user-confirmed reasons, and revision records to help travelers recover earlier judgments when revisiting candidates, while examining how to prevent outdated or erroneous interpretations from accumulating.}

\textbf{Representing Arrangement Intent and Experience.} Current projections focus on adding or replacing a single place and do not fully express repeated visits, route-based activities, or detailed timing and ordering requirements. Travel time and distance also provide an incomplete account of fatigue, meal rhythms, and other experiential factors. Simulations grounded in editable traveler representations and geographic information offer another approach to examining mismatches between plans and personal needs~\cite{huang2026alteratlas}. \revised{Future work could combine richer activity representations with experience-based simulation to connect local revision previews with whole-plan review, evaluating whether these extensions improve judgment or introduce additional interpretation costs.}

\textbf{Bounded Assistance within Existing Plans.} DRIFT primarily responds to user-captured content rather than finding complementary options from established routes and preferences, and does not support consolidated comparison among multiple new candidates. Research combining recommendation, planning, and memory suggests opportunities for using historical information alongside current requirements in personalized travel assistance~\cite{chen2024travelagent}. \revised{Future work could explore local suggestions grounded in the current route, budget, and user-confirmed preferences while preserving the main arrangements users wish to retain.} Evaluation should examine whether these suggestions reduce search effort without causing unwanted interruptions or narrowing exploration.

\textbf{Platform Bias.} Discoveries in our study primarily came from Rednote, Ctrip, and Dianping. Platform rankings, commercial promotion, and differences in content coverage can shape what travelers encounter and retain. Source associations support inspection of this context but do not remove these biases. Future work should expand platforms, languages, and content types, examine the distribution of sources behind candidates and evidence, and explore ways to communicate coverage and information gaps.

\textbf{Evaluation Scope and External Validity.} Our study involved 12 participants aged 21--26 who revised provided itineraries in two 20-minute tasks. It revealed interactions among continued browsing, alternative assessment, and successive revision, but did not examine cross-session planning, collaboration, or enacted trips. Future studies could investigate candidate revisitation, decision-context retention, and bounded assistance through longer-term planning with self-selected destinations, and incorporate feedback from actual trips to assess itinerary feasibility and experience.

\section{Conclusion}
\label{sec:conclusion}
New interests continue to emerge through browsing even after a travel itinerary has taken shape. Our formative study highlighted the work involved in retaining discoveries, relating them to existing arrangements, and deciding how to revise a plan. These findings informed DRIFT, which \revised{supports \textit{Continuous Discovery Integration} and \textit{Consequence-aware Plan Revision} by retaining selected content as editable, source-linked planning candidates and previewing how adding or replacing a place would affect existing activities, routes, and timing.} Travelers can inspect these consequences before adopting a revision or defer the decision and reconsider the discovery later.

\revised{A comparative study with 12 participants found that travelers retained more source links with DRIFT, reported higher satisfaction with their final itineraries, and experienced lower perceived workload. Behavioral and interview findings further showed how participants screened discoveries, weighed alternative revisions, and revisited undecided candidates as their itineraries changed.} \revised{DRIFT offers a design approach for human--AI collaboration in which discoveries and plans co-evolve: preserving emerging interests and their context while making the consequences of changing existing arrangements available for inspection.} This approach supports decisions that develop over time and remain open to reconsideration as circumstances change. \revised{We see this work as a step toward human--AI systems for ongoing planning, where exploring new possibilities and revising existing commitments inform one another, while users retain control over when and how their plans change.}

\bibliographystyle{ACM-Reference-Format}
\bibliography{sample-base}

\clearpage
\appendix

\section{Prompts for Two-Stage Place and Evidence Extraction}
\label{app:interest-representation-prompts}

The following prompts specify candidate extraction, textual evidence grounding, and supplementary image evidence analysis.

\begin{lstlisting}[
  style=driftprompt,
  caption={Prompt for the Quick Object Pass.},
  label={lst:quick-object-pass}
]
You are an expert in collecting places for travel planning. This stage helps a
traveler quickly extract candidate backend nodes from the current content and
select the nodes that interest them.

Identify candidate Objects and produce editable Object Drafts. Do not segment
Evidence, analyze images, resolve conflicting claims, or explain your reasoning.

[INPUT]

Title:
{{title}}

Content:
{{content}}

Source URL:
{{source_url}}

[OBJECT IDENTIFICATION]

1. Identify all independent travel places in the order in which they first
   appear. A place Object should denote an entity that can reasonably be
   searched for or located on a map. Use an inspiration Object only for
   travel-relevant content that cannot yet be grounded to a specific place.

2. Do not merge several places merely because they occur in the same source.
   Return all identified candidates, even when the source mentions many places.

3. Keep each place name concise, specific, and suitable for map search:
   - retain only the identity of the place in name;
   - do not include prices, activities, evaluations, post titles, or affective
     modifiers;
   - retain branch or district information for chain businesses when available;
   - add a city or district when needed to disambiguate the place.

[FIELD EXTRACTION]

4. Extract only the fields needed for rapid inspection and editing: name,
   aliases, location, activity, time, and attributes.

5. Fill opening_hours, price, and rating only when they are explicitly stated
   in the source. Otherwise, use null.

6. visit_duration is an editable planning suggestion:
   - use a value between 15 and 480 minutes in 15-minute increments;
   - convert an explicit duration to an integer number of minutes;
   - if no duration is stated, estimate it conservatively from the place type,
     scale, activities, and other available context;
   - do not use the duration of an entire trip as the duration of one place.

7. This stage does not produce Evidence. Set each Object's evidence_refs to an
   empty array.

[OUTPUT]

Return valid JSON only. Do not return Markdown, explanations, or text outside
the JSON object. Use the following schema:

{
  "node_type": "poi | multi-location | snippet",
  "suggested_title": "short display title",
  "objects": [
    {
      "object_id": "obj_01",
      "type": "place | inspiration",
      "name": "map-searchable object name",
      "aliases": [],
      "location": {
        "address": "",
        "city": ""
      },
      "activity": [],
      "evidence_refs": [],
      "time": {
        "visit_duration": 90,
        "opening_hours": null
      },
      "attributes": {
        "price": null,
        "rating": null
      }
    }
  ]
}

[FINAL CHECK]

- Represent each independent place as a separate Object.
- Keep opening_hours, price, and rating null when they are not explicit.
- Ensure visit_duration is a reasonable, editable integer number of minutes.
- Return directly parseable JSON.
\end{lstlisting}

\begin{lstlisting}[
  style=driftprompt,
  caption={Prompt for the Selected Evidence Pass.},
  label={lst:selected-evidence-pass}
]
You are an expert in collecting travel places and grounding source evidence.
The traveler has reviewed, edited, and saved a subset of the Object Drafts
generated during the Quick Object Pass .

Extract decision-relevant Evidence and Constraints for only these saved
Objects, and establish traceable Evidence-Object links. Do not discover
additional places or expand the selected Object set.

[INPUT]

Title:
{{title}}

Original content:
{{content}}

Source URL:
{{source_url}}

Objects selected and saved by the traveler:
{{selected_objects}}

Each selected Object includes its persistent node_id, first-pass object_id,
and saved name, location, and visit_duration.

[SCHEMA]

Reuse the Object schema defined in the Quick Object Pass prompt. Retain
the object_id of each selected Object and populate its evidence_refs. Return
Sources, Evidences, Objects, and Constraints using this structure:
{
  "sources": [
    {
      "source_id": "source_01",
      "source_url": "",
      "raw_text": "complete original content",
      "platform": "xiaohongshu | web | unknown",
      "captured_at": null
    }
  ],
  "evidences": [
    {
      "evidence_id": "ev_01",
      "source_id": "source_01",
      "modality": "text",
      "content": "traceable source passage",
      "evidence_type": "activity",
      "object_refs": ["obj_01"]
    }
  ],
  "objects": ["Objects following the first-pass schema"],
  "constraints": [
    {
      "object_id": "obj_01",
      "type": "opening_hours | reservation | duration | other",
      "value": "",
      "evidence_refs": ["ev_01"]
    }
  ]
}

[EVIDENCE EXTRACTION]

1. Extract information that can affect travel decisions or execution,
   including place characteristics and activities, location and transportation,
   visit duration, opening hours, price, reservation requirements, current
   status, route advice, and consequential restrictions.

2. Ignore title restatements, generic praise, repeated modifiers, hashtags, and
   promotional language that adds no decision-relevant fact.

3. Copy each textual Evidence item verbatim as a continuous passage from the
   input content, preserving its original language for exact source highlighting.
   Do not paraphrase or translate. Merge adjacent text about the same Object
   and decision dimension; split text about different Objects or attributes.

4. Return at most three description-type Evidence items per Object, including
   descriptive support for reservations, closures, or access restrictions.
   Evidence for activity, location.address, time.*, and attributes.* follows
   the source content without a fixed item limit. Omit redundant material.

[EVIDENCE-OBJECT GROUNDING]

5. Add an object_id to Evidence.object_refs only when the source explicitly
   refers to that Object. If attribution is uncertain, use:

   "object_refs": []

   Do not force an association based on proximity or general knowledge.

6. Never share a price, activity, rating, opening time, duration, or reservation
   requirement across Objects merely because the places appear in the same
   source.

7. Evidence.object_refs and Object.evidence_refs must be reciprocal. Populate
   an Object's activity, opening_hours, price, or rating only when Evidence
   linked to that Object supports the field. Otherwise, leave it empty or null.

[DURATION AND CONSTRAINTS]

8. If the source explicitly states a visit duration, extract a
   time.visit_duration Evidence item. If no duration is stated, a reasonable
   estimate may use the place type, scale, activities, and other context, but
   do not create source Evidence for the estimate. Do not overwrite a
   saved visit_duration.

9. Represent reservation requirements, closures, capacity limits, event
   periods, and entry conditions as Constraints supported by evidence_refs.
   Preserve conflicting claims as separate Evidence items rather than deciding
   which claim is correct.

[EVIDENCE TYPES]

evidence_type must be one of:
- description
- location.address
- activity
- time.visit_duration
- time.opening_hours
- attributes.price
- attributes.rating
- unresolved

Use description for Evidence supporting reservation, closure, capacity, or
entry Constraints, and cite it through Constraint.evidence_refs.

[OUTPUT]

Return valid JSON only. In the returned representation:
- sources.raw_text retains the complete original content;
- objects contains only the Objects selected by the traveler;
- object_id is retained from the corresponding selected Object;
- no additional candidate place is introduced; and
- saved name, location, and visit_duration remain unchanged.

[FINAL CHECK]

- Check that object_refs and evidence_refs are reciprocal.
- Check that populated Object fields and Constraints have supporting Evidence.
- Check that no information has leaked across places.
- Return directly parseable JSON and no explanation.
\end{lstlisting}

\begin{lstlisting}[
  style=driftprompt,
  caption={Supplementary prompt for image Evidence.},
  label={lst:image-evidence-pass}
]
You are analyzing images in the background to supplement a travel-planning
representation. The following Objects have already been identified from text:
{{object_catalog}}

The catalog contains each Object's object_id and name. Analyze the supplied
images in input order. Use the original input language for descriptions;
preserve legible text in its original language without translation.

Return JSON only:
{
  "evidences": [
    {
      "image_index": 0,
      "content": "A short description of observable content, without image URLs",
      "evidence_type": "description|location.address|activity|time.opening_hours|attributes.price|attributes.rating|unresolved",
      "object_refs": ["obj_01"]
    }
  ]
}

Rules:
- Describe only visible text or recognizable content in the image.
- Assign object_refs only when a sign, landmark, or visible text clearly
  identifies the corresponding Object.
- Do not associate an image with an Object merely because both occur in
  the same post.
- If the association is uncertain, use evidence_type="unresolved" and
  object_refs=[].
- Do not infer prices, ratings, opening hours, or place identities.
- Return Evidence only; do not create additional Objects.
\end{lstlisting}

\begingroup

\section{User Study Participants and Condition Assignments}
\label{app:study-participants}

Travel-planning frequency refers to trips participants led or substantially helped plan in the previous year.

\begin{table*}[ht]
\centering
\small
\caption{Participants' experience and condition assignments. B denotes Baseline, D denotes DRIFT, W denotes Wanrong, and J denotes Jixi.}
\label{tab:participant-assignment}
\begin{tabular}{llllll}
\toprule
Participant & Trips planned & LLM use & AI travel planning & First & Second \\
\midrule
P01 & 3--5 & Several times/week & Tried, then stopped & D--W & B--J \\
P02 & 3--5 & Almost daily & Tried, then stopped & B--W & D--J \\
P03 & More than 5 & Almost daily & Frequent & B--J & D--W \\
P04 & 1--2 & Almost daily & Frequent & D--J & B--W \\
P05 & 1--2 & Almost daily & Occasional & D--J & B--W \\
P06 & 1--2 & Almost daily & Tried, then stopped & D--W & B--J \\
P07 & More than 5 & Almost daily & Frequent & B--J & D--W \\
P08 & 3--5 & Almost daily & Occasional & B--W & D--J \\
P09 & 1--2 & Almost daily & Frequent & B--W & D--J \\
P10 & 3--5 & Almost daily & Occasional & D--W & B--J \\
P11 & More than 5 & Several times/week & Frequent & D--J & B--W \\
P12 & 3--5 & Almost daily & Occasional & B--J & D--W \\
\bottomrule
\end{tabular}
\end{table*}
\endgroup

\begingroup

\section{Behavioral Measures and Event Definitions}
\label{app:behavior-definitions}

\begin{table*}[ht]
\centering
\small
\caption{Definitions of behavioral measures and events used in the evaluation.}
\label{tab:behavior-definitions}
\begin{tabular}{p{0.23\textwidth}p{0.72\textwidth}}
\toprule
Measure or event & Definition \\
\midrule
Time to first revision & Elapsed time from task start to the first successful itinerary change. \\
Retained source links & Source links retained in the submitted itinerary. \\
Newly added places & Places in the final itinerary that were absent from the initial itinerary. \\
Capture & A successful save of captured content; duplicate persistence echoes are excluded. A save may create multiple candidates. \\
Map Inspection & Place-marker clicks and clicks enabling route display. Route closing and automatic map updates are excluded. \\
Spatial Projection & A successful projection request, including repeated requests for the same candidate. \\
Apply (Comparison) & A successful commitment originating from the place-level Projection entry. \\
Apply (Direct) & A successful commitment originating from a specified insertion or replacement entry. \\
Defer & A projection set aside without applying the proposed change. Each projection contributes at most one Defer. \\
Deferral rate & Defer count divided by successful projection count, calculated per participant. \\
Plan Edit & A successful reorder that changes an item's position, or a successful itinerary-item deletion. \\
\bottomrule
\end{tabular}
\end{table*}

In the sequence figure, adjacent events in the same category are merged, numbers indicate repetition counts, and horizontal position represents action order.
\endgroup

\begingroup
\section{User Study Questionnaire}
\label{app:questionnaire}

\subsection{Part A: Participant Background}
\begin{enumerate}
    \item \textbf{Participant ID:} Enter your assigned participant ID (e.g., P01).
    \item \textbf{Study group:} Record the assigned study group.
    \item \textbf{Gender:} What is your gender? (Male; Female.)
    \item \textbf{Age:} How old are you? (Open response.)
    \item \textbf{Travel-planning experience:} In the past year, how many trips have you led or substantially helped plan? (Never; 1--2; 3--5; More than 5.)
    \item \textbf{Information sources:} Which sources do you usually use when planning trips? Select all that apply. (Rednote; Dianping; Douyin or other short-video platforms; travel-service platforms such as Ctrip, Tongcheng, or Zhixing; WeChat official accounts; search engines; Other.)
    \item \textbf{LLM use:} How frequently do you use large language models, such as ChatGPT, Claude, DeepSeek, Kimi, or Qwen? (Rarely or never; A few times a month; A few times a week; Almost daily.)
    \item \textbf{AI-assisted travel planning:} Have you used AI tools to generate travel plans? (Never; Tried but stopped; Occasionally; Frequently.)
    \item \textbf{Destination familiarity:} How familiar are you with each destination? Rate Wanrong and Jixi separately, from 1 (Not at all familiar) to 7 (Very familiar).
\end{enumerate}

\subsection{Part B: Planning Experience}
Seven-point scales: 1 (Not at all able) to 7 (Fully able), except Q9: 1 (Not at all easy) to 7 (Very easy).

\begin{enumerate}
    \item[\textbf{Q1.}] \textbf{Place--information association:} I could associate travel information in posts with the specific places it described.
    \item[\textbf{Q2.}] \textbf{Planning-information retention:} I could retain place information needed for itinerary planning, such as location or suggested visit duration.
    \item[\textbf{Q3.}] \textbf{Source retrieval:} When I needed to check information, I could find the original posts that informed the places I added or used as replacements.
    \item[\textbf{Q4.}] \textbf{Conflicting-information assessment:} When sources gave inconsistent information about the same place, I could identify the points of disagreement and make a judgment.
    \item[\textbf{Q5.}] \textbf{Route compatibility:} I could judge whether a new place would fit along the day's route.
    \item[\textbf{Q6.}] \textbf{Assessment of alternative arrangements:} Before changing the itinerary, I could compare how different arrangements would affect the existing itinerary.
    \item[\textbf{Q7.}] \textbf{Replacement trade-offs:} When considering replacing an existing place with a new one, I could compare the characteristics of the two places and the trade-offs involved.
    \item[\textbf{Q8.}] \textbf{Deferring and revisiting decisions:} When I was undecided about a place, I could continue arranging other activities and return to the decision later.
    \item[\textbf{Q9.}] \textbf{Ease of implementing revisions:} Once I had decided on a change, I could easily incorporate it into the current itinerary.
    \item[\textbf{Q10.}] \textbf{Control over revision scope:} I could change only the parts that needed adjustment while keeping the other arrangements unchanged.
\end{enumerate}

\subsection{Part C: Perceived Workload (NASA-TLX)}
\begin{enumerate}
    \item \textbf{Mental demand:} How mentally demanding was this task in terms of thinking and judgment? (1 = Very low; 7 = Very high.)
    \item \textbf{Physical demand:} How physically demanding was operating the tools during this task? (1 = Very low; 7 = Very high.)
    \item \textbf{Temporal demand:} How much time pressure did you experience during this task? (1 = Very low; 7 = Very high.)
    \item \textbf{Effort:} How much effort did you put into achieving your desired result? (1 = Very little; 7 = A great deal.)
    \item \textbf{Performance:} How would you rate your performance on this task? (1 = Very good; 7 = Very poor.)
    \item \textbf{Frustration:} How much frustration, irritation, or stress did you experience? (1 = Very low; 7 = Very high.)
\end{enumerate}

\subsection{Part D: System Usability Scale (SUS)}
Five-point scale: 1 (Strongly disagree) to 5 (Strongly agree).
\begin{enumerate}
    \item I would like to use this workflow frequently.
    \item I found this workflow unnecessarily complex.
    \item I thought this workflow was easy to use.
    \item I would need help from a technical person to use this workflow.
    \item I found the various functions in this workflow well integrated.
    \item I thought there was too much inconsistency in this workflow.
    \item I would imagine that most people could learn to use this workflow very quickly.
    \item I found this workflow cumbersome to use.
    \item I felt confident using this workflow.
    \item I needed to learn many things before I could get started with this workflow.
\end{enumerate}

\subsection{Part E: Final-Itinerary Satisfaction}
\textbf{How satisfied are you with your final itinerary?} 1 (Extremely dissatisfied) to 7 (Extremely satisfied).

\subsection{Part F: DRIFT Component Satisfaction}
\textbf{How satisfied are you with each of the following DRIFT functions?} 1 (Very dissatisfied) to 7 (Very satisfied); Did not use.
\begin{enumerate}
    \item \textbf{Source/Capture:} Saving posts as items linked to their sources.
    \item \textbf{Evidence Alignment:} Checking where a piece of information came from in the original post.
    \item \textbf{Spatial Projection:} Previewing how adding or replacing a place would change the itinerary before applying the change.
    \item \textbf{Field Comparison:} Comparing detailed information about a new place and an existing place when considering a replacement.
    \item \textbf{Evidence Comparison:} Comparing supporting evidence from different sources.
    \item \textbf{Apply, Defer, and Reorder:} Applying or deferring a change, or adjusting the activity order.
\end{enumerate}
\endgroup

\begingroup

\onecolumn
\section{Full Results for the Ten Planning-Experience Items}
\label{app:questionnaire-results}

Tables~\ref{tab:rq-descriptive-results} and~\ref{tab:rq-wilcoxon-results} report results for all ten planning-experience items. Each item has 12 paired responses; higher ratings indicate greater perceived capability or ease. Item wording and anchors appear in Appendix~\ref{app:questionnaire}.

\begin{table}[!ht]
\centering
\small
\caption{Descriptive results and paired effect sizes for Q1--Q10 ($N=12$). Differences are DRIFT minus Baseline.}
\label{tab:rq-descriptive-results}
\begin{tabular}{lcccc}
\toprule
Item & Baseline $M$ ($SD$) & DRIFT $M$ ($SD$) & Mean difference [95\% CI] & $d_z$ \\
\midrule
Q1 & 4.50 (1.51) & 6.42 (0.90) & +1.92 [1.00, 2.83] & 1.33 \\
Q2 & 3.08 (1.00) & 6.58 (0.51) & +3.50 [2.76, 4.24] & 3.00 \\
Q3 & 3.33 (1.07) & 6.75 (0.62) & +3.42 [2.50, 4.33] & 2.37 \\
Q4 & 3.58 (0.79) & 5.25 (1.22) & +1.67 [0.72, 2.62] & 1.11 \\
Q5 & 3.67 (1.23) & 6.75 (0.45) & +3.08 [2.25, 3.92] & 2.35 \\
Q6 & 2.58 (1.08) & 6.33 (0.65) & +3.75 [2.81, 4.69] & 2.53 \\
Q7 & 3.50 (1.38) & 5.75 (0.97) & +2.25 [1.20, 3.30] & 1.36 \\
Q8 & 3.83 (1.19) & 5.92 (1.16) & +2.08 [0.80, 3.37] & 1.03 \\
Q9 & 3.58 (0.90) & 6.50 (0.90) & +2.92 [2.08, 3.75] & 2.22 \\
Q10 & 4.83 (1.40) & 6.33 (0.98) & +1.50 [0.62, 2.38] & 1.09 \\
\bottomrule
\end{tabular}
\end{table}

The effect size $d_z$ is the mean paired difference divided by the sample standard deviation of paired differences, using all 12 pairs. Positive values favor DRIFT. Confidence intervals describe mean paired differences; they are distinct from the Wilcoxon hypothesis tests.

\begin{table}[!ht]
\centering
\small
\caption{Two-sided exact Wilcoxon signed-rank results for Q1--Q10. Holm correction is applied across these ten comparisons only.}
\label{tab:rq-wilcoxon-results}
\begin{tabular}{lrrrr}
\toprule
Item & Nonzero pairs & $W$ & Exact $p$ & Holm-adjusted $p$ \\
\midrule
Q1 & 9 & 0 & 0.0039 & 0.0156 \\
Q2 & 12 & 0 & 0.0005 & 0.0049 \\
Q3 & 11 & 0 & 0.0010 & 0.0068 \\
Q4 & 8 & 0 & 0.0078 & 0.0234 \\
Q5 & 12 & 0 & 0.0005 & 0.0049 \\
Q6 & 12 & 0 & 0.0005 & 0.0049 \\
Q7 & 10 & 0 & 0.0020 & 0.0098 \\
Q8 & 9 & 1.5 & 0.0117 & 0.0234 \\
Q9 & 11 & 0 & 0.0010 & 0.0068 \\
Q10 & 10 & 2.5 & 0.0098 & 0.0234 \\
\bottomrule
\end{tabular}
\end{table}

Zero paired differences were excluded from the signed-rank calculation, and tied absolute differences received average ranks. The statistic $W$ is the smaller of the positive and negative rank sums. Exact two-sided $p$-values were obtained by enumerating all sign assignments of the nonzero ranked differences. Nonzero-pair counts vary because some participants gave equal ratings to both workflows. Values are rounded for display; correction used unrounded $p$-values.
\endgroup

\end{document}